%% file: main.tex
\documentclass{article}
\usepackage{iclr2027_conference,times}

\input{math_commands.tex}

\usepackage{hyperref}
\usepackage{url}

\usepackage{amsmath}
\usepackage{amssymb}
\usepackage{mathtools}
\usepackage{booktabs,graphicx}
\usepackage{tabularx}
\usepackage{subcaption}

\usepackage{amsmath,amssymb}
\usepackage{algorithm}
\usepackage{algpseudocode}
\usepackage{natbib} % Usually provided by the conference template.
\usepackage{wrapfig}

\usepackage{amsthm}

\usepackage{graphicx}

\usepackage{algorithm}
\usepackage{algpseudocode}

\usepackage{booktabs}
\usepackage{graphicx}
\usepackage[table]{xcolor}

\usepackage{listings}

\lstdefinestyle{teamrouteprompt}{
    basicstyle=\ttfamily\footnotesize,
    columns=fullflexible,
    keepspaces=true,
    breaklines=true,
    breakatwhitespace=true,
    showstringspaces=false,
    numbers=none,
    frame=single,
    framesep=5pt,
    aboveskip=0.6\baselineskip,
    belowskip=0.6\baselineskip
}

\definecolor{TableHead}{HTML}{ECEAF2}
\definecolor{RowGray}{HTML}{F2F2F2}
\definecolor{OursBg}{HTML}{FFE6E6}
\definecolor{GainColor}{HTML}{E64B35}
\definecolor{LossColor}{HTML}{00A6B2}

\newcommand{\resbest}[1]{\textcolor{red}{\textbf{#1}}}
\newcommand{\ressecond}[1]{\textcolor{blue}{\underline{#1}}}

\newcommand{\resdown}[2]{%
  #1\textsubscript{\textcolor{LossColor}{\ensuremath{\downarrow}#2}}}

\newtheorem{proposition}{Proposition}
\newtheorem{theorem}{Theorem}

\hypersetup{
  hidelinks,
  pdftitle={Route Teams, Not Agents: Team-Value Learning for Multi-Agent Reasoning},
  pdfauthor={Hengjia Liang}
}

\title{Route Teams, Not Agents:\\
Team-Value Learning for\\
Multi-Agent Reasoning}
\author{%
Hengjia Liang \\
Independent Researcher \\
\texttt{lianghengjia666@gmail.com}
}

\iclrfinalcopy

\renewcommand{\eqref}[1]{\textup{(\ref{#1})}}

\begin{document}
\maketitle
\lhead{Accepted at ICLR 2027}

\begin{abstract}
Effective multi-agent reasoning requires selecting agents that
work well together rather than simply assembling strong individuals.
Complementarity, redundancy, and team-size effects make individual
suitability an incomplete guide to collective performance.
We introduce \textbf{TeamRoute}, which separates offline outcome
learning from online constraint-aware routing.
Its Experience Brain combines context-dependent role, pairwise,
and cardinality factors in a latent score space and decodes them
into quality and resource estimates.
The Rational Scheduler uses skill- and capacity-aware optimal
transport to generate candidates, then applies the frozen predictor
to screen resource budgets and minimize predicted cost within a
quality tolerance.
This separation allows runtime budgets and preferences to change
without retraining the predictor.
Our analysis characterizes a limitation of additive latent scores
and derives a conditional quality-loss bound involving prediction
error, quality tolerance, and candidate restriction.
Experiments across diverse reasoning benchmarks show improved
average accuracy and favorable accuracy--budget trade-offs.
Ablations and diagnostic experiments further support structured
set-level prediction, selection among unseen agent combinations,
and transport-guided candidate generation.
\end{abstract}

\input{secs/0_intro}
\input{secs/1_2_related}
\input{secs/1_1_pre}
\input{secs/1_method}
\input{secs/2_exp}

\input{secs/3_conclu}

\section*{AI Use Statement}

Generative AI tools assisted with manuscript drafting and
editing, literature search, figure preparation, and result interpretation.
The authors take responsibility for the final manuscript,
including its claims, references, and experimental reporting.

\bibliography{references}
\bibliographystyle{iclr2027_conference}

\input{secs/4_app}

\end{document}

%% file: math_commands.tex
\usepackage{amsmath,amsfonts,bm}

\def\eqref#1{equation~\ref{#1}}
\def\1{\bm{1}}

\DeclareMathAlphabet{\mathsfit}{\encodingdefault}{\sfdefault}{m}{sl}
\SetMathAlphabet{\mathsfit}{bold}{\encodingdefault}{\sfdefault}{bx}{n}

%% file: secs/0_intro.tex
\section{Introduction}
\label{sec:introduction}

\begin{wrapfigure}{R}{0.39\textwidth}
    \centering
    \includegraphics[width=\linewidth]{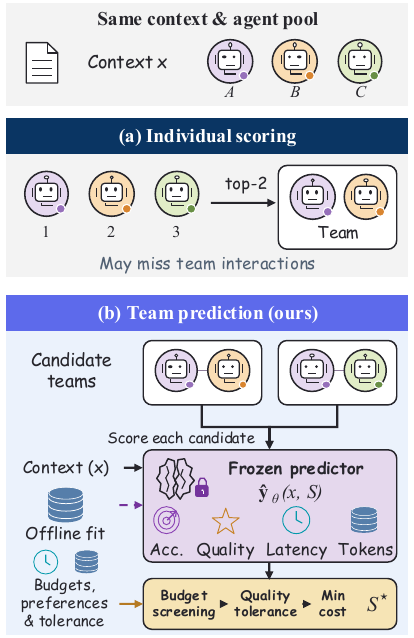}
    \caption{\textbf{From individual scoring to team prediction.}
    TeamRoute predicts collective outcomes to guide team selection.}
    \label{fig:intro}
\end{wrapfigure}

Large language model (LLM)-based multi-agent systems improve
reasoning by coordinating agents with different roles and
capabilities.
Through response exchange, task decomposition, and verification,
collaborating agents can address problems that are difficult for
an individual agent.
Role-based workflows and multi-agent debate illustrate the potential
of this approach~\citep{metagpt,multiagent_debate}.
However, effective collaboration requires more than assembling
capable agents.
The system must determine which agents should work together for
the current context and available resources.
Selecting agents solely for their individual competence can
miss complementary contributions or introduce redundant work.
This motivates our central premise, \emph{route teams, not agents}. Figure~\ref{fig:intro} illustrates the distinction between
individual scoring and team-level outcome prediction.

Existing approaches organize collaboration through structured
workflows, optimized communication topologies, and adaptive routing.
GPTSwarm~\citep{zhuge2024gptswarm} optimizes agent computations and
connectivity, while G-Designer~\citep{gdesigner} constructs
task-conditioned communication graphs.
DyLAN~\citep{dylan} selects agents using contribution-based
importance scores.
Related work also studies expert coordination and agent
initialization~\citep{zhang2025kabb,tian2025agentinit}.
These approaches demonstrate the importance of adapting
collaboration to the task.
Nevertheless, individual importance and communication suitability
do not directly specify the collective quality and resource
consumption of an alternative agent combination.
Our focus is to predict these outcomes explicitly and use them
to compare candidate sets under the current deployment conditions.

Two challenges motivate this design.
First, \textbf{collective performance is context-dependent and
non-additive}.
An agent's contribution depends on its teammates and the current
reasoning requirements.
Two capable solution generators may produce overlapping arguments,
whereas a verifier with weaker standalone performance may identify
errors that neither generator detects.
Activation size introduces further variation because additional
agents can improve capability coverage but also increase redundancy
and execution costs.
Second, \textbf{the preferred combination depends on resource
constraints and quality--cost preferences}.
A useful set may become unavailable or exceed the current token
or latency budget.
These challenges call for separating the estimation of collective
outcomes from the criterion used to select an executable set.

We introduce \textbf{TeamRoute}, a team-value-guided framework
that decouples offline outcome learning from online agent routing.
The \textbf{Experience Brain} learns from sampled agent-set
executions to predict correctness, answer quality, latency, and
token consumption.
It combines context-dependent role contributions, pairwise
synergies, and cardinality effects in a latent score space,
then decodes these scores into outcome estimates.
This structured parameterization captures composition-dependent
relationships without treating individual contributions as
sufficient statistics for collective performance.
The \textbf{Rational Scheduler} maps the current context to skill
demands and uses capacity-aware optimal transport to construct
candidate sets.
The frozen predictor then guides sequential budget screening,
quality-tolerance filtering, and predicted-cost minimization.

The two components serve complementary purposes.
Transport restricts the candidate search, while set-level
prediction compares collective quality and resource requirements.
Runtime constraints and preferences enter the decision layer,
allowing the same learned predictor to be reused without parameter
updates.
Our theoretical analysis establishes a representation limitation
of additive latent scores and provides a conditional quality-loss
bound for the selection rule.
Experiments on nine benchmarks show improved average accuracy
and higher accuracy under the evaluated token and latency budgets.
Component ablations, unseen-combination evaluation, and candidate
coverage analysis examine the mechanisms behind these results.
Our contributions are as follows:

\begin{itemize}
    \item \textbf{Structured collective-outcome learning.}
    We develop the Experience Brain to model agent-set outcomes
    through context-dependent role, pairwise, and cardinality
    factors in a latent score space.

    \item \textbf{Constraint-aware agent selection.}
    We combine skill- and capacity-aware OT candidate generation
    with budget screening, quality-tolerance filtering, and
    cost minimization using a frozen outcome predictor.

    \item \textbf{Theoretical and empirical analysis.}
    We characterize an additive-score limitation and derive a
    conditional selection-quality bound.
    Experiments assess overall performance, component effects,
    unseen-combination selection, candidate quality, and
    accuracy under different resource budgets.
\end{itemize}

%% file: secs/1_2_related.tex
\section{Related Work}
\label{sec:related_work}

\subsection{LLM-Based Multi-Agent Collaboration}
\label{sec:rw_collaboration}

LLM-based multi-agent systems organize collaboration through
response exchange, role specialization, and aggregation.
AutoGen~\citep{wu2023autogen} provides programmable multi-agent
conversations, while MoA~\citep{wang2025moa} aggregates responses
through a layered architecture.
To automate collaboration design, GPTSwarm~\citep{zhuge2024gptswarm}
optimizes agent computations and connectivity,
G-Designer~\citep{gdesigner} learns task-conditioned
communication graphs, and ARG-Designer~\citep{li2026assemble}
jointly generates agent roles and communication structures.
AFlow~\citep{zhang2025aflow} instead searches over executable
workflows using execution feedback.
These approaches emphasize how collaboration is organized.
TeamRoute focuses on evaluating alternative agent sets under
a fixed execution protocol, predicting their collective
outcomes rather than introducing a new communication topology.

\subsection{Adaptive Model and Agent Routing}
\label{sec:rw_routing}

Adaptive routing allocates computation according to the query
or intermediate reasoning state.
RouteLLM~\citep{ong2025routellm} learns model selection from
preference data to balance response quality and cost.
SpecReason~\citep{pan2025specreason} combines small-model
reasoning with larger-model verification, while
STEER~\citep{lee2026steer} uses model confidence for step-level
routing.
For multi-agent systems, MasRouter~\citep{yue2025masrouter}
coordinates collaboration modes, role allocation, and model
assignment.
DMoA~\citep{wu2026dmoa} dynamically activates agents through
recurrent routing and entropy-based test-time adaptation.
We study the same context-aware agent-routing setting as DMoA
but adopt a different decision mechanism: a frozen predictor
evaluates complete candidate sets, and the scheduler applies
budget screening, quality filtering, and cost minimization.
This separates learned execution outcomes from changing
runtime constraints and preferences.

% \subsection{Set Function Learning and Constrained Optimization}
% \label{sec:rw_set_learning}

% Permutation-invariant networks provide general tools for
% learning from sets.
% Deep Sets~\citep{zaheer2017deep} combines shared element
% transformations, symmetric aggregation, and a nonlinear
% readout, while Set Transformer~\citep{lee2019set} models
% interactions through attention.
% Our role, pairwise, and cardinality decomposition introduces
% a structured inductive bias for predicting agent-set outcomes,
% rather than seeking greater general expressivity.
% The decision layer is also related to predict-then-optimize:
% Smart ``Predict, then Optimize''~\citep{elmachtoub2022smart}
% incorporates downstream decision error into predictor training.
% In contrast, we learn outcome vectors with supervised
% prediction and keep the runtime selection criterion separate.
% Our candidate generator builds on generalized Sinkhorn
% scaling for relaxed-marginal transport~\citep{chizat2018scaling}.
% Transport guides the search, whereas predicted collective
% quality and cost determine the final selection.

%% file: secs/1_1_pre.tex
\section{Problem Formulation}
\label{sec:preliminaries}

We consider an agent pool $\mathcal A=\{a_1,\ldots,a_N\}$,
where $a_i=(\mathcal M_i,\mathcal P_i,\mathcal T_i)$ comprises
a language model, a role profile, and available tools.
Given query $u$, let $\mathcal H_t$ denote the shared context
at reasoning step $t$, with $\mathcal H_1=u$.
A fixed encoder produces $x_t=\phi(\mathcal H_t)\in\mathbb R^d$.
The router activates a set of agent indices $S_t\subseteq[N]$,
where $[N]=\{1,\ldots,N\}$ and $1\leq|S_t|\leq K\leq N$.

Selected agents execute in parallel using the shared context,
their role instructions, and their available tools.
Their responses construct the context for a subsequent step:
\begin{equation}
\label{eq:step_execution}
\begin{aligned}
o_{t,i}&=a_i(\mathcal H_t),\qquad i\in S_t,\\
\mathcal H_{t+1}
&=\operatorname{Concat}
\bigl(u,\{(i,o_{t,i}):i\in S_t\}\bigr).
\end{aligned}
\end{equation}

To evaluate a selected set, a fixed task-specific protocol $\Pi$
produces an answer through synthesis or answer selection:
\begin{equation}
\label{eq:answer_readout}
\widehat a_t
=
\operatorname{Readout}_{\Pi}
\bigl(\mathcal H_t,\{(i,o_{t,i}):i\in S_t\}\bigr).
\end{equation}
Correctness and quality labels evaluate this answer, and resource
measurements cover its associated execution under $\Pi$.
The readout defines the output being scored, whereas
Eq.~\eqref{eq:step_execution} defines information passed to a
subsequent reasoning step.
Agent configurations and the task protocol are held fixed when
comparing alternative sets.
The routing objective is to select agents suited to the current
context while balancing collective answer quality and execution cost.

%% file: secs/1_method.tex
\section{Method}
\label{sec:method}

\begin{figure}[t]
    \centering
    \includegraphics[width=\linewidth]{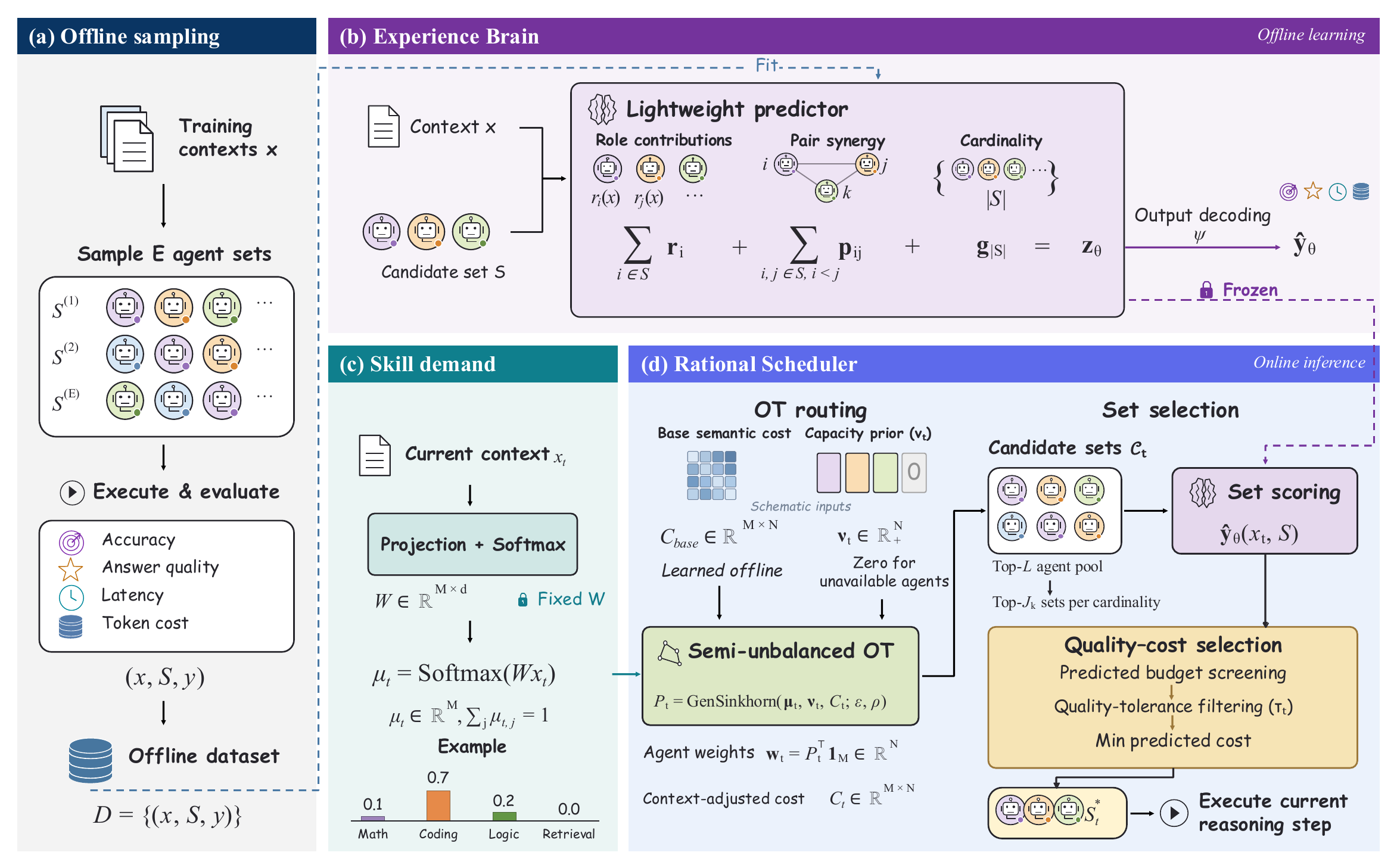}
    \caption{\textbf{Overview of TeamRoute.}
    Offline executions of sampled agent sets provide supervision
    for the Experience Brain.
    During online routing, skill-demand estimation and
    capacity-aware transport guide candidate generation.
    The frozen predictor then supports budget screening,
    quality-tolerance filtering, and predicted-cost minimization
    before the selected agents execute.}
    \label{fig:framework}
\end{figure}

TeamRoute separates offline learning of collective outcomes from
online agent routing.
The \textbf{Experience Brain} predicts the quality and execution
costs of an agent set.
The \textbf{Rational Scheduler} uses skill- and capacity-aware
optimal transport to construct candidates, then applies the frozen
predictor through budget screening, quality-tolerance filtering,
and cost minimization (Figure~\ref{fig:framework}).

\subsection{Experience Brain: Learning Collective Outcomes}
\label{sec:experience_brain}

\paragraph{Execution-level supervision.}

For each training context $\mathcal H$, represented by
$x=\phi(\mathcal H)$, we execute sampled agent sets under a fixed
answer-production and evaluation protocol.
Each observation evaluates the selected agents' responses through
the task-specific synthesis or answer-selection procedure.
This yields $\mathcal D=\{(x,S,\mathbf y^{\mathrm{obs}})\}$, with
\begin{equation}
\label{eq:team_outcomes}
\mathbf y(x,S)
=
\mathbb E[\mathbf y^{\mathrm{obs}}\mid x,S]
=
\bigl[
y^{\mathrm{acc}},
y^{\mathrm{qual}},
y^{\mathrm{lat}},
y^{\mathrm{tok}}
\bigr]^{\top}.
\end{equation}
The components describe correctness probability, normalized answer
quality, latency, and token consumption.
Quality labels and costs refer to the same execution protocol;
offline grading is excluded from execution costs.
They do not implicitly represent the return of an unspecified
future routing policy.

\paragraph{Structured prediction.}

We decompose \emph{pre-link scores}, rather than decoded
probabilities and costs, into role, pairwise, and cardinality terms:
\begin{equation}
\label{eq:team_value}
\mathbf z_{\theta}(x,S)
=
\sum_{i\in S}\mathbf r_i(x)
+
\sum_{\substack{i,j\in S\\i<j}}\mathbf p_{ij}(x)
+
\mathbf g_{|S|}(x),
\qquad
\widehat{\mathbf y}_{\theta}(x,S)
=
\psi(\mathbf z_{\theta}(x,S)).
\end{equation}
All factors are vector-valued outputs of indexed heads sharing a
feature network over $x$.
Role terms capture context-dependent agent contributions, pair
terms capture complementarity or redundancy, and cardinality terms
capture activation-size effects.
Unordered pair indexing makes the prediction invariant to the
enumeration order of $S$.
The coordinate-wise decoder $\psi$ uses sigmoid links for correctness
and quality, and nonnegative log-cost decoding for resource estimates.

Training combines correctness cross-entropy, quality regression,
and regression on log-transformed execution costs:
\begin{equation}
\label{eq:training_loss}
\mathcal L(\theta)
=
\mathcal L_{\mathrm{acc}}
+
\mathcal L_{\mathrm{qual}}
+
\lambda_{\mathrm{cost}}\mathcal L_{\mathrm{cost}}.
\end{equation}
Here, $\lambda_{\mathrm{cost}}\geq0$ weights resource prediction.
Appendix~\ref{app:predictor_details} specifies the heads, links,
and losses.
The predictor is frozen after training, separating outcome
estimation from runtime preferences.
In particular, decoded log-cost estimates are not assumed to be
unbiased estimates of expected resource consumption.

\subsection{Rational Scheduler: Transport-Guided Candidates}
\label{sec:rational_scheduler}

\paragraph{Skill demand and semantic costs.}

An offline-fitted projection maps the current context to demands
over $M$ skills:
\begin{equation}
\label{eq:skill_demand}
\boldsymbol\mu_t
=
\operatorname{Softmax}(Wx_t),
\qquad
W\in\mathbb R^{M\times d}.
\end{equation}
For normalized skill embeddings $\mathbf e_m$ and offline-adapted
agent embeddings $\widetilde{\mathbf e}_i$, define
\begin{equation}
\label{eq:contextual_cost}
C_{\mathrm{base},mi}
=
1-\mathbf e_m^\top\widetilde{\mathbf e}_i,
\qquad
C_t
=
\operatorname{diag}(\mathbf 1_M+\boldsymbol\mu_t)
C_{\mathrm{base}}.
\end{equation}
Highly demanded skills receive both more transport mass and a
larger mismatch penalty.
The projection and semantic embeddings are constructed from training
data only and remain frozen; their construction is described in
Appendix~\ref{app:offline_semantics}.

\paragraph{Semi-unbalanced transport.}

Let $b_{t,i}\geq0$ be agent $i$'s available execution capacity and
$\mathcal I_t=\{i:b_{t,i}>0\}$.
For nonempty $\mathcal I_t$, normalize positive capacities as
$\nu_{t,i}=b_{t,i}/\sum_{j\in\mathcal I_t}b_{t,j}$ on
$\mathcal I_t$, with zero mass elsewhere.
We solve
\begin{equation}
\label{eq:capacity_ot}
\begin{aligned}
P_t^\star
\in
\operatorname*{arg\,min}_{P\geq0}
\quad&
\langle C_t,P\rangle
+
\varepsilon
\sum_{m=1}^{M}\sum_{i\in\mathcal I_t}
P_{mi}(\log P_{mi}-1)
\\
&+
\rho\,
\operatorname{KL}_{\mathcal I_t}
(P^\top\mathbf 1_M\|\boldsymbol\nu_t)
\\
\text{subject to}\quad&
P\mathbf 1_N=\boldsymbol\mu_t,
\qquad
P_{mi}=0\quad(i\notin\mathcal I_t),
\end{aligned}
\end{equation}
where $\varepsilon,\rho>0$ and
$\operatorname{KL}_{\mathcal I_t}(\mathbf a\|\mathbf b)
=
\sum_{i\in\mathcal I_t}
[a_i\log(a_i/b_i)-a_i+b_i]$.
The skill marginal is exact, while agent capacities provide a soft
prior rather than hard column bounds.
Generalized Sinkhorn scaling yields a numerical plan $P_t$;
updates are given in Appendix~\ref{app:sinkhorn}.

\paragraph{Discrete candidate construction.}

Column masses define agent weights
$\mathbf w_t=P_t^\top\mathbf 1_M$.
We form a candidate agent pool
\begin{equation}
\label{eq:role_pool}
\mathcal R_t
=
\operatorname{TopL}_{i\in\mathcal I_t}(w_{t,i})
\cup
\mathcal R_{\mathrm{req}},
\end{equation}
where $\mathcal R_{\mathrm{req}}$ contains mandatory agent indices.
Routing is deferred if no agents are available or a mandatory agent
is unavailable.
For admissible cardinalities
$\mathcal K\subseteq\{1,\ldots,K\}$, let
$\mathcal G_{t,k}
=
\{S\subseteq\mathcal R_t:
|S|=k,\ \mathcal R_{\mathrm{req}}\subseteq S\}$.
Retaining up to $J_k$ sets per cardinality gives
\begin{align}
s_{\mathrm{OT},t}(S)
&=
\frac{1}{|S|}
\sum_{i\in S}
\log\!\bigl(\max(w_{t,i},\eta)\bigr),
\label{eq:transport_set_score}\\
\mathcal C_t
&=
\bigcup_{k\in\mathcal K}
\operatorname{TopJ_k}_{S\in\mathcal G_{t,k}}
s_{\mathrm{OT},t}(S),
\label{eq:candidate_collection}
\end{align}
where $\eta>0$ is a numerical safeguard.
Candidate-ranking ties use deterministic agent-index ordering.
This bounds predictor evaluations by
$|\mathcal C_t|\leq\sum_kJ_k$ without executing the candidates online.
Transport determines the shortlist, whereas the Experience Brain
compares collective outcomes.

\subsection{Sequential Quality--Cost Selection}
\label{sec:set_selection}

Let $\mathcal E_t$ contain all available sets satisfying the
cardinality and mandatory-agent constraints.
The true expected-budget feasible family is
\begin{equation}
\label{eq:ideal_feasibility}
\mathcal F_t
=
\left\{
S\in\mathcal E_t:
y^{\mathrm{lat}}(x_t,S)\leq B_t^{\mathrm{lat}},
\;
y^{\mathrm{tok}}(x_t,S)\leq B_t^{\mathrm{tok}}
\right\}.
\end{equation}
Online screening uses predicted costs instead, giving
$\mathcal V_t=\mathcal C_t\cap\widehat{\mathcal F}_t$.
An empty collection leads to deferral.

For nonnegative quality weights $\boldsymbol\alpha_t$ with
$\|\boldsymbol\alpha_t\|_1=1$ and cost weights
$\boldsymbol\lambda_t\geq0$, define
\begin{equation}
\label{eq:quality_cost}
\begin{aligned}
Q_t(S)
&=
\alpha_{t,\mathrm{acc}}y^{\mathrm{acc}}(x_t,S)
+
\alpha_{t,\mathrm{qual}}y^{\mathrm{qual}}(x_t,S),\\
c_t(S)
&=
\lambda_{t,\mathrm{lat}}
\frac{y^{\mathrm{lat}}(x_t,S)}{s_{\mathrm{lat}}}
+
\lambda_{t,\mathrm{tok}}
\frac{y^{\mathrm{tok}}(x_t,S)}{s_{\mathrm{tok}}}.
\end{aligned}
\end{equation}
Here, $s_{\mathrm{lat}},s_{\mathrm{tok}}>0$ are fixed
training-derived reference scales.
Predicted quantities $\widehat Q_t$ and $\widehat c_t$ use decoded
outcomes $\widehat{\mathbf y}_{\theta}$.
For nonempty $\mathcal V_t$, the scheduler retains near-best-quality
candidates and then minimizes cost:
\begin{align}
\mathcal V_t(\tau_t)
&=
\left\{
S\in\mathcal V_t:
\widehat Q_t(S)
\geq
\max_{S'\in\mathcal V_t}\widehat Q_t(S')-\tau_t
\right\},
\label{eq:quality_tolerance_set}\\
S_t^\star
&\in
\operatorname*{arg\,min}_{S\in\mathcal V_t(\tau_t)}
\widehat c_t(S),
\label{eq:online_selection}
\end{align}
where $\tau_t\geq0$.
Ties favor higher predicted quality, followed by deterministic
agent-index ordering.
Zero tolerance prioritizes maximum predicted quality; a positive
tolerance permits lower-cost alternatives.

Before dispatch, execution slots are reserved and routing is retried
if availability has changed.
The selected agents execute in parallel under the fixed protocol,
with $S_t=S_t^\star$ and the context update defined in
Eq.~\eqref{eq:step_execution}.
Slot reservation controls execution capacity, but predicted cost
screening alone does not ensure per-execution budget compliance.

\subsection{Theoretical Analysis}
\label{sec:decision_analysis}

\paragraph{Limitations of additive scores.}

Because prediction includes nonlinear decoding, we analyze
additivity in the pre-link score space.
Fix context $x$, a background set $B$, and distinct indices
$i,j,\ell,h$ outside $B$.
Write $S_{ab}=B\cup\{a,b\}$ and
$\mathcal Q_B=\{S_{ij},S_{\ell h},S_{ih},S_{\ell j}\}$,
assuming all these sets are in the prediction domain.
For correctness probabilities in $(0,1)$, define
$f_x(S)=\operatorname{logit}(y^{\mathrm{acc}}(x,S))$ and
\begin{equation}
\label{eq:four_team_contrast}
\Xi_x
=
f_x(S_{ij})
+
f_x(S_{\ell h})
-
f_x(S_{ih})
-
f_x(S_{\ell j}).
\end{equation}

\begin{proposition}[Additive-score limitation]
\label{prop:additive_limit}
Every score model
$A_x(S)=\sum_{a\in S}f_a(x)+h_{|S|}(x)$ satisfies
\begin{equation}
\label{eq:additive_lower_bound}
\max_{S\in\mathcal Q_B}|f_x(S)-A_x(S)|
\geq
|\Xi_x|/4.
\end{equation}
\end{proposition}

Pair factors permit nonzero score contrasts that individual and
cardinality terms cannot express.
This is a restriction on additive scores, not on arbitrary
permutation-invariant networks or nonlinear output probabilities.

\paragraph{Selection quality.}

The next result first compares against the screened candidates
actually used by the scheduler, then states the additional
condition needed for comparison with a truly feasible oracle.

\begin{theorem}[Decision error decomposition]
\label{thm:decision_error}
Suppose $\mathcal V_t\neq\varnothing$ and
\begin{equation}
\label{eq:quality_prediction_error}
\max_{S\in\mathcal V_t}
|\widehat Q_t(S)-Q_t(S)|
\leq\epsilon_t.
\end{equation}
Then
\begin{equation}
\label{eq:screened_quality_bound}
0
\leq
\max_{S\in\mathcal V_t}Q_t(S)-Q_t(S_t^\star)
\leq
2\epsilon_t+\tau_t.
\end{equation}
If additionally
\begin{equation}
\label{eq:screening_assumption}
\mathcal V_t
=
\mathcal C_t\cap\mathcal F_t
\neq\varnothing,
\end{equation}
define
\begin{align}
S_t^{\mathrm{oracle}}
&\in
\operatorname*{arg\,max}_{S\in\mathcal F_t}Q_t(S),
\label{eq:ideal_team_selection}\\
\Delta_t^{\mathrm{cand}}
&=
Q_t(S_t^{\mathrm{oracle}})
-
\max_{S\in\mathcal C_t\cap\mathcal F_t}Q_t(S).
\label{eq:candidate_gap}
\end{align}
Then
\begin{equation}
\label{eq:decision_error_bound}
0
\leq
Q_t(S_t^{\mathrm{oracle}})-Q_t(S_t^\star)
\leq
2\epsilon_t+\tau_t+\Delta_t^{\mathrm{cand}}.
\end{equation}
\end{theorem}

The bound separates scoring error, quality tolerance, and
candidate restriction.
It is a conditional one-step result and does not imply exact
budget screening, optimal true cost, or multi-step guarantees.
Proofs are given in Appendices~\ref{app:proof_additive}
and~\ref{app:proof_decision}.

%% file: secs/2_exp.tex
% Replacement for secs/2_exp.tex in LaTeX v6; preserve the existing template.
% Result provenance follows the authors' latest confirmation: the six Ours
% results and the re-evaluated DMoA results are measured results.
% Append benchmark_references.bib to references.bib before compiling.
% Before submission, complete the protocol items in MANUAL_CHANGES.md.
% In particular, do not infer the final GSM8K/DS-1000 splits or HumanEval
% generation/post-processing protocol from superseded archived runs.

\section{Experiments}
\label{sec:experiments}

% We evaluate task accuracy across mathematical reasoning and code
% generation, examine the contribution of the routing components,
% and characterize the execution cost of a logged configuration.

\subsection{Experimental Setup}

\subsubsection{Datasets.}
We evaluate our method on 9 representative benchmarks spanning diverse reasoning settings.
Specifically, we use MMLU~\citep{hendrycks2020measuring} to evaluate broad-domain reasoning;
GSM8K~\citep{gsm8k_cobbe2021}, MultiArith~\citep{roy2015solving}, SVAMP~\citep{patel2021nlp}, and AQuA~\citep{ling2017program} for mathematical reasoning;
HumanEval~\citep{chen2021evaluating} and DS-1000~\citep{ds1000_lai2023} for coding ability;
HotpotQA~\citep{yang2018hotpotqa} for multi-hop question answering;
and DDXPlus~\citep{fansi2022ddxplus} for medical diagnosis reasoning.

\subsubsection{Baselines.}
We compare our method against a broad spectrum of multi-agent systems, including static methods such as CoT~\citep{wei2022chain}, Self-Consistency~\citep{wang2023selfconsistency}, Chain, Tree, Star, Complete Graph, Random Graph, AutoGen~\citep{wu2023autogen}, MoA~\citep{wang2025moa}, and LLM-Debate~\citep{multiagent_debate};
spatially adaptive methods including GPTSwarm~\citep{zhuge2024gptswarm}, G-Designer~\citep{gdesigner}, ARG-Designer~\citep{li2026assemble}, and SafeSieve~\citep{zhang2025safesieve};
and temporally adaptive methods such as AFlow~\citep{zhang2025aflow}, SpecReason~\citep{pan2025specreason}, STEER~\citep{lee2026steer}, and DMoA~\citep{wu2026dmoa}. 
% Moreover, results of these methods are taken from DMoA~\cite{wu2026dmoa}.

\subsubsection{Implementation Details}
TeamRoute uses \texttt{gpt-oss-120b} for its task-specific agents.
We encode contexts with a frozen \texttt{all-MiniLM-L6-v2}
model, using embedding dimension $d=384$.
The Experience Brain uses a shared feature network and indexed
role, pairwise, and cardinality heads.
Their latent scores are decoded into correctness, quality,
latency, and token estimates.
During inference, a frozen skill-demand projection and
semi-unbalanced OT generate candidate sets.
The frozen Brain then supports budget screening,
quality-tolerance filtering, and cost minimization.
Selected agents execute in parallel, with answer production
following the fixed task protocol.

\input{tables/main}
\subsection{Experimental Results}

\subsubsection{Main Results}
\label{sec:main_results}

Table~\ref{tab:main_results} compares TeamRoute with single-agent,
multi-agent, and adaptive routing baselines.
TeamRoute achieves the highest average accuracy and leads on all
evaluated benchmarks except GSM8K, where DMoA performs better.
The improvements span different reasoning domains rather than
being restricted to a single task family.

DMoA is the strongest competing baseline across the table.
Relative to DMoA, TeamRoute shows its largest advantage on
DS-1000, alongside improvements on AQuA, SVAMP, and HumanEval.
The gains on MMLU, MultiArith, HotpotQA, and DDXPlus are more
modest, indicating task-dependent benefits.
Several fixed-topology configurations underperform Vanilla on
individual benchmarks, showing that collaboration alone does
not ensure better accuracy.
TeamRoute also outperforms the other reported adaptive routing
and orchestration baselines across the evaluated tasks.
The following analyses examine the contributions of set-level
prediction and candidate generation to this overall performance.

\subsection{Ablation Study}
\label{sec:ablation}
\input{tables/abl}

Table~\ref{tab:ablation-results} examines team-level prediction
and OT-guided candidate generation.
The full model achieves the best or joint-best accuracy across
the evaluated benchmarks.

\paragraph{Team-level modeling and selection.}
Removing pairwise interactions markedly reduces accuracy on
AQuA, while removing cardinality modeling degrades both HumanEval
and AQuA.
These results support explicit interaction and activation-size
factors in the latent outcome scores.
The full predictor also outperforms DeepSets, favoring the
structured parameterization in this setting.
Its advantage over Best Fixed supports context-dependent
selection rather than reusing one agent combination.

\paragraph{OT-guided candidate generation.}
Softmax routing and random proposals reduce accuracy relative
to the full model across all evaluated tasks.
Removing skill conditioning leaves HumanEval unchanged but
substantially degrades AQuA, indicating task-dependent benefits
from explicit skill demand.
On MultiArith, random proposals cause a larger decline than
the individual modeling ablations.
These comparisons support guided candidate construction without
implying that every component contributes equally on every task.

\subsection{Generalization to Unseen Agent Combinations}
\label{sec:unseen_combinations}
\input{tables/unseen}

We remove complete agent combinations from training and
validation while retaining coverage of their members, pairs,
and activation sizes.
All predictors are retrained on the filtered data and select
from the same held-out candidate family, independently of OT.
As shown in Table~\ref{tab:unseen_combinations}, Full Brain
outperforms w/o Pair and DeepSets on all evaluated benchmarks,
with the clearest advantage on HumanEval.
These results support reusing structured factors to guide
selection among unobserved combinations of known agents.
They do not test generalization to new agent identities.
The holdout protocol is described in
Appendix~\ref{app:unseen_combinations}.

\subsection{Candidate Coverage and Selection Quality}
\label{sec:candidate_quality}
\input{tables/coverage}

We compare Random, Softmax, and OT using the same frozen Brain
and matched candidate budgets.
This diagnostic uses stochastic proposals in place of the main
scheduler's deterministic candidate truncation.
Coverage measures whether at least one candidate answers
correctly, while final accuracy evaluates the selected candidate.
Table~\ref{tab:candidate_quality} shows that OT achieves the
highest coverage and final accuracy on all evaluated benchmarks.
The improvement in final accuracy is particularly visible on
HumanEval despite relatively small coverage differences.
OT also yields the smallest coverage--accuracy gap, indicating
a more effective interaction between its proposals and the
fixed selector.
Final accuracy reaches coverage on MultiArith, whereas selection
gaps remain on HumanEval and AQuA.
These are empirical candidate diagnostics rather than direct
measurements of the feasible-oracle gap in the theoretical bound.
The protocol is specified in Appendix~\ref{app:candidate_quality}.

\subsection{Execution-Cost Analysis}
\label{sec:execution_cost}

\begin{wrapfigure}{r}{0.48\textwidth}
    \centering
    \begin{minipage}[t]{0.48\linewidth}
        \centering
        \includegraphics[width=\linewidth]
        {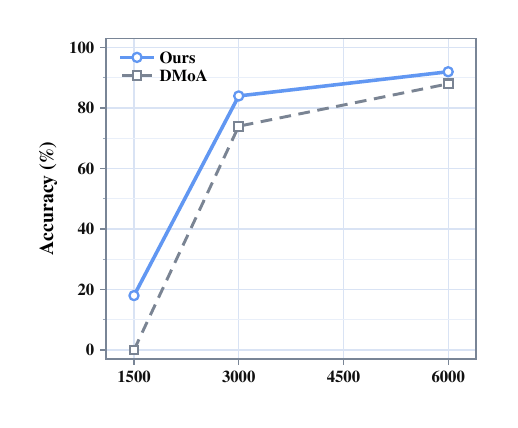}
        \par\smallskip
        {\scriptsize (a) Token budget}
    \end{minipage}
    \hfill
    \begin{minipage}[t]{0.45\linewidth}
        \centering
        \includegraphics[width=\linewidth]
        {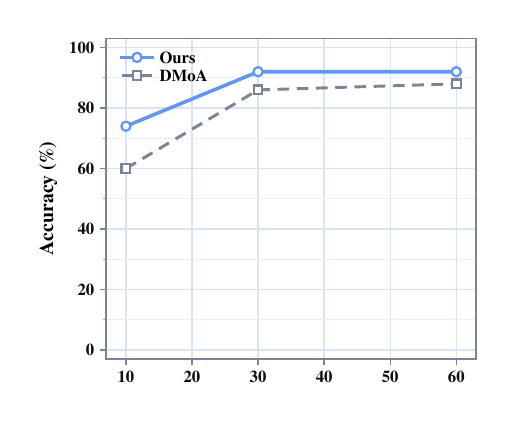}
        \par\smallskip
        {\scriptsize (b) Latency budget (s)}
    \end{minipage}
    \caption{
        Accuracy under token- and latency-budget sweeps,
        with the other resource budget held fixed.
    }
    \label{fig:cost_efficiency}
\end{wrapfigure}

Figure~\ref{fig:cost_efficiency} compares TeamRoute and DMoA
under varying token and latency budgets.
TeamRoute achieves higher accuracy at every evaluated setting,
with larger advantages under tighter constraints.
Both methods deteriorate at the smallest token budget, showing
that severe resource restrictions remain challenging.
The gaps narrow as budgets increase but remain positive.
In the latency sweep, TeamRoute reaches its observed accuracy
plateau before the largest budget, whereas DMoA continues to
improve.
These results support a favorable accuracy--budget trade-off
within the evaluated settings.
The budget configurations are given in
Appendix~\ref{app:cost_protocol}.

% Place immediately after the subsection heading
% and before the analysis paragraph.

\subsection{Scalability}
\label{sec:scalability}

\begin{wrapfigure}{R}{0.45\textwidth}
    \centering
    \includegraphics[width=\linewidth]{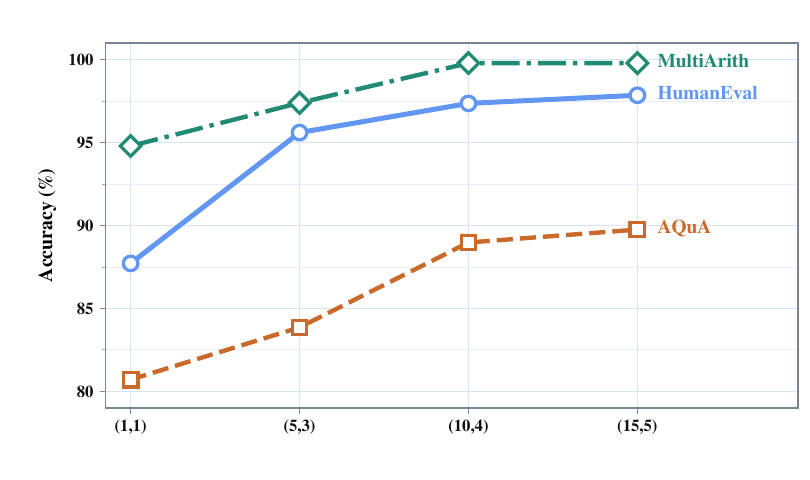}
    \caption{
        Accuracy across scaling configurations on
        HumanEval, AQuA, and MultiArith.
    }
    \label{fig:scalability}
\end{wrapfigure}

Figure~\ref{fig:scalability} varies the configuration $(N,K)$,
where $N$ denotes the number of agents in the pool and $K$
the maximum number that can be activated in a routing decision.
HumanEval improves as these configurations scale up, while
AQuA benefits more from the larger settings.
MultiArith reaches a plateau earlier and maintains its performance.
Thus, expanding the agent pool and activation limit yields
task-dependent gains rather than uniform improvements.
Because $N$ and $K$ vary jointly, the experiment characterizes
their combined effect, not their separate contributions.
It evaluates accuracy across system configurations rather than
computational scaling or zero-shot adaptation to new agents.
The evaluated configurations are listed in
Appendix~\ref{app:scalability_settings}.

Illustrative role configurations are provided in
Appendix~\ref{app:showcases}.

%% file: tables/main.tex
% ============================================================

\definecolor{TableHeader}{RGB}{236,234,242}
\definecolor{TableStripe}{RGB}{243,243,243}
\definecolor{TableOurs}{RGB}{255,231,231}
\definecolor{TableGain}{RGB}{245,70,45}
\definecolor{TableLoss}{RGB}{0,165,185}

% Highest score, including ties.
\providecommand{\tblbest}[1]{%
  \textcolor{red}{\ensuremath{\mathbf{#1}}}}

% Second-highest distinct score, including ties.
\providecommand{\tblsecond}[1]{%
  \textcolor{blue}{\ensuremath{\underline{#1}}}}

% Differences relative to Vanilla, measured in percentage points.
\providecommand{\tblup}[2]{%
  \ensuremath{{#1}_{%
    \textcolor{TableGain}{\scriptscriptstyle\uparrow #2}}}}

\providecommand{\tbldown}[2]{%
  \ensuremath{{#1}_{%
    \textcolor{TableLoss}{\scriptscriptstyle\downarrow #2}}}}

% ============================================================
% Main-results table
% ============================================================
\begin{table*}[t]
\centering

\caption{
Accuracy (\%) across nine benchmarks.
\textcolor{red}{Red} and \textcolor{blue}{blue} indicate
the highest and second-highest distinct displayed scores
in each column, respectively.
Subscripts indicate percentage-point differences from Vanilla.
Avg.\ is the unweighted arithmetic mean of the nine
displayed scores.
}
\label{tab:main_results}

\begingroup
\small
\setlength{\tabcolsep}{3pt}
\renewcommand{\arraystretch}{1.15}

\resizebox{\textwidth}{!}{%
\begin{tabular}{@{}l*{10}{c}@{}}
\toprule

\rowcolor{TableHeader}
\textbf{Methods}
& \textbf{MMLU}
& \textbf{GSM8K}
& \textbf{MultiArith}
& \textbf{SVAMP}
& \textbf{AQuA}
& \textbf{HumanEval}
& \textbf{DS-1000}
& \textbf{HotpotQA}
& \textbf{DDXPlus}
& \textbf{Avg.} \\

\midrule

Vanilla
& 80.47
& 87.15
& 93.40
& 87.25
& 69.27
& 73.28
& 38.40
& 82.35
& 56.40
& 74.22 \\

% ============================================================
% Single-Agent Systems
% ============================================================
\midrule
\multicolumn{11}{@{}l}{%
  \textbf{\textit{Single-Agent Systems}}} \\

\rowcolor{TableStripe}
CoT
& \tblup{81.85}{1.38}
& \tblup{87.35}{0.20}
& \tblup{93.60}{0.20}
& \tblup{87.90}{0.65}
& \tblup{72.40}{3.13}
& \tblup{74.05}{0.77}
& \tblup{42.35}{3.95}
& \tbldown{81.04}{1.31}
& \tblup{64.22}{7.82}
& 76.08 \\

SC
& \tblup{82.95}{2.48}
& \tblup{87.66}{0.51}
& \tblup{94.40}{1.00}
& \tblup{87.40}{0.15}
& \tblup{71.85}{2.58}
& \tblup{75.82}{2.54}
& \tbldown{37.66}{0.74}
& \tbldown{82.24}{0.11}
& \tblup{66.43}{10.03}
& 76.27 \\

% ============================================================
% Multi-Agent Systems
% ============================================================
\midrule
\multicolumn{11}{@{}l}{%
  \textbf{\textit{Multi-Agent Systems}}} \\

\rowcolor{TableStripe}
Chain
& \tblup{82.40}{1.93}
& \tblup{87.23}{0.08}
& \tbldown{92.88}{0.52}
& \tbldown{87.16}{0.09}
& \tblup{69.85}{0.58}
& \tblup{73.40}{0.12}
& \tbldown{38.25}{0.15}
& \tbldown{80.77}{1.58}
& \tblup{65.28}{8.88}
& 75.25 \\

Tree
& \tblup{81.55}{1.08}
& \tbldown{86.35}{0.80}
& \tbldown{92.95}{0.45}
& \tblup{88.25}{1.00}
& \tblup{71.44}{2.17}
& \tblup{75.33}{2.05}
& \tblup{43.50}{5.10}
& \tbldown{81.50}{0.85}
& \tblup{69.25}{12.85}
& 76.68 \\

\rowcolor{TableStripe}
Star
& \tbldown{79.64}{0.83}
& \tbldown{85.25}{1.90}
& \tbldown{93.25}{0.15}
& \tblup{87.60}{0.35}
& \tbldown{68.50}{0.77}
& \tblup{76.28}{3.00}
& \tblup{41.82}{3.42}
& \tblup{83.52}{1.17}
& \tblup{68.25}{11.85}
& 76.01 \\

Complete Graph
& \tblup{82.75}{2.28}
& \tblup{88.05}{0.90}
& \tblup{94.73}{1.33}
& \tblup{88.20}{0.95}
& \tblup{70.44}{1.17}
& \tblup{84.25}{10.97}
& \tblup{45.05}{6.65}
& \tblup{83.35}{1.00}
& \tblup{70.35}{13.95}
& 78.57 \\

\rowcolor{TableStripe}
Random Graph
& \tblup{83.20}{2.73}
& \tblup{88.25}{1.10}
& \tblup{94.80}{1.40}
& \tbldown{87.10}{0.15}
& \tblup{70.16}{0.89}
& \tblup{84.14}{10.86}
& \tblup{47.48}{9.08}
& \tblup{84.28}{1.93}
& \tblup{70.44}{14.04}
& 78.87 \\

AutoGen
& \tblup{83.25}{2.78}
& \tblup{89.40}{2.25}
& \tblup{95.05}{1.65}
& \tblup{88.15}{0.90}
& \tblup{71.50}{2.23}
& \tblup{83.50}{10.22}
& \tblup{48.55}{10.15}
& \tblup{83.25}{0.90}
& \tblup{71.83}{15.43}
& 79.39 \\

\rowcolor{TableStripe}
LLM-Debate
& \tblup{83.28}{2.81}
& \tblup{89.95}{2.80}
& \tblup{95.45}{2.05}
& \tblup{88.30}{1.05}
& \tblup{73.52}{4.25}
& \tblup{85.24}{11.96}
& \tblup{49.26}{10.86}
& \tblup{84.55}{2.20}
& \tblup{71.33}{14.93}
& 80.10 \\

MoA
& \tblup{82.65}{2.18}
& \tblup{88.52}{1.37}
& \tblup{94.50}{1.10}
& \tblup{88.24}{0.99}
& \tbldown{67.35}{1.92}
& \tblup{82.48}{9.20}
& \tblup{39.75}{1.35}
& \tblup{84.02}{1.67}
& \tblup{71.85}{15.45}
& 77.71 \\

\rowcolor{TableStripe}
DMoA
& \tblup{\tblsecond{91.35}}{10.88}
& \tblup{\tblbest{98.87}}{11.72}
& \tblup{\tblsecond{99.15}}{5.75}
& \tblup{\tblsecond{94.76}}{7.51}
& \tblup{\tblsecond{86.60}}{17.33}
& \tblup{\tblsecond{95.62}}{22.34}
& \tblup{\tblsecond{64.34}}{25.94}
& \tblup{\tblsecond{90.38}}{8.03}
& \tblup{\tblsecond{83.37}}{26.97}
& $\tblsecond{89.38}$ \\

% ============================================================
% Adaptive Routing and Orchestration
% ============================================================
\midrule
\multicolumn{11}{@{}l}{%
  \textbf{\textit{Adaptive Routing and Orchestration}}} \\

\rowcolor{TableStripe}
GPTSwarm
& \tblup{83.80}{3.33}
& \tblup{90.20}{3.05}
& \tblup{96.28}{2.88}
& \tblup{87.28}{0.03}
& \tblup{75.44}{6.17}
& \tblup{87.14}{13.86}
& \tblup{52.35}{13.95}
& \tblup{85.40}{3.05}
& \tblup{75.57}{19.17}
& 81.50 \\

G-Designer
& \tblup{84.63}{4.16}
& \tblup{93.35}{6.20}
& \tblup{97.60}{4.20}
& \tblup{89.52}{2.27}
& \tblup{76.30}{7.03}
& \tblup{89.40}{16.12}
& \tblup{54.82}{16.42}
& \tblup{87.66}{5.31}
& \tblup{76.42}{20.02}
& 83.30 \\

\rowcolor{TableStripe}
ARG-Designer
& \tblup{85.04}{4.57}
& \tblup{94.40}{7.25}
& \tblup{97.35}{3.95}
& \tblup{88.95}{1.70}
& \tblup{79.48}{10.21}
& \tblup{88.25}{14.97}
& \tblup{55.60}{17.20}
& \tblup{86.45}{4.10}
& \tblup{76.03}{19.63}
& 83.51 \\

SafeSieve
& \tblup{84.65}{4.18}
& \tblup{93.20}{6.05}
& \tblup{97.80}{4.40}
& \tblup{90.10}{2.85}
& \tblup{80.40}{11.13}
& \tblup{90.15}{16.87}
& \tblup{53.73}{15.33}
& \tblup{87.22}{4.87}
& \tblup{77.94}{21.54}
& 83.91 \\

\rowcolor{TableStripe}
AFlow
& \tblup{83.22}{2.75}
& \tblup{89.50}{2.35}
& \tblup{94.28}{0.88}
& \tbldown{86.48}{0.77}
& \tblup{78.20}{8.93}
& \tblup{89.25}{15.97}
& \tblup{46.82}{8.42}
& \tblup{90.04}{7.69}
& \tblup{74.25}{17.85}
& 81.34 \\

SpecReason
& \tblup{84.20}{3.73}
& \tblup{91.40}{4.25}
& \tblup{95.40}{2.00}
& \tblup{87.62}{0.37}
& \tblup{81.36}{12.09}
& \tblup{91.22}{17.94}
& \tblup{50.08}{11.68}
& \tblup{88.29}{5.94}
& \tblup{76.58}{20.18}
& 82.91 \\

\rowcolor{TableStripe}
STEER
& \tblup{84.40}{3.93}
& \tblup{93.50}{6.35}
& \tblup{95.82}{2.42}
& \tblup{87.40}{0.15}
& \tblup{82.66}{13.39}
& \tblup{89.02}{15.74}
& \tblup{51.34}{12.94}
& \tblup{89.35}{7.00}
& \tblup{75.20}{18.80}
& 83.19 \\

% ============================================================
% Ours
% ============================================================
\midrule
\rowcolor{TableOurs}

% Sum of the nine displayed scores = 823.70.
% Avg. = 823.70 / 9 = 91.522222... -> 91.52.
TeamRoute
& \tblup{\tblbest{91.81}}{11.34}
& \tblup{\tblsecond{97.40}}{10.25}
& \tblup{\tblbest{99.80}}{6.40}
& \tblup{\tblbest{97.11}}{9.86}
& \tblup{\tblbest{88.98}}{19.71}
& \tblup{\tblbest{97.37}}{24.09}
& \tblup{\tblbest{76.89}}{38.49}
& \tblup{\tblbest{90.67}}{8.32}
& \tblup{\tblbest{83.67}}{27.27}
& $\tblbest{91.52}$ \\

\bottomrule
\end{tabular}%
}

\endgroup
\end{table*}

%% file: tables/abl.tex
% ============================================================
% Preamble: include each package and definition only once.
%

\definecolor{TableHead}{RGB}{236,234,242}
\definecolor{OursBg}{RGB}{255,231,231}
\definecolor{RowGray}{RGB}{243,243,243}
\definecolor{TableLoss}{RGB}{0,165,185}

% Highest score, including ties.
\providecommand{\resbest}[1]{%
  \textcolor{red}{\textbf{#1}}}

% Second-highest distinct score, including ties.
\providecommand{\ressecond}[1]{%
  \textcolor{blue}{\underline{#1}}}

% Drop from Full, measured in percentage points.
\providecommand{\resdown}[2]{%
  #1\textsubscript{%
    \textcolor{TableLoss}{\ensuremath{\downarrow #2}}}}

% No change relative to Full.
\providecommand{\reszero}[1]{%
  #1\textsubscript{\textcolor{gray}{0.00}}}

% ============================================================
% Main text: place after the subsection heading and
% immediately before the analysis paragraph.
% ============================================================
\begin{table}[t]
\centering

\caption{Ablation accuracy (\%).}
\label{tab:ablation-results}

\begingroup
\footnotesize
\setlength{\tabcolsep}{2.5pt}
\renewcommand{\arraystretch}{1.15}

\begin{tabular}{@{}lccc@{}}
\toprule

\rowcolor{TableHead}
\textbf{Methods}
& \textbf{HumanEval}
& \textbf{AQuA}
& \textbf{MultiArith} \\

\midrule

\rowcolor{OursBg}
\textbf{TeamRoute}
& 97.37
& 88.98
& 99.80 \\

% ============================================================
% Team-level modeling and selection
% ============================================================
\midrule

\rowcolor{RowGray}
w/o Pair
& 96.49
& 76.38
& 99.60 \\

w/o Cardinality
& 90.35
& 80.71
& 99.60 \\

\rowcolor{RowGray}
w/ DeepSets
& 93.86
& 85.83
& 99.60 \\

w/ Best Fixed
& 96.49
& 81.89
& 99.20 \\

% ============================================================
% OT-guided candidate generation
% ============================================================
\midrule

\rowcolor{RowGray}
w/o Skill
& 97.37
& 74.80
& 99.40 \\

w/ Softmax
& 93.86
& 85.43
& 99.60 \\

\rowcolor{RowGray}
w/ Random
& 93.86
& 84.25
& 97.60 \\

\bottomrule
\end{tabular}%

\endgroup
\end{table}

% The ablation analysis paragraph follows here.

%% file: tables/unseen.tex
% Place after the corresponding subsection heading
% and immediately before its analysis paragraph.
% ============================================================

\definecolor{TableHead}{RGB}{236,234,242}
\definecolor{OursBg}{RGB}{255,231,231}
\definecolor{RowGray}{RGB}{243,243,243}

% Highest score, including ties.
\providecommand{\resbest}[1]{%
  \textcolor{red}{\textbf{#1}}}

% Second-highest distinct score, including ties.
\providecommand{\ressecond}[1]{%
  \textcolor{blue}{\underline{#1}}}

\begin{wrapfigure}{R}{0.45\textwidth}
    \centering
% \begin{table}[t]
\centering

\caption{
Accuracy (\%) on unseen agent combinations.
}
\label{tab:unseen_combinations}

\begingroup
\footnotesize
\setlength{\tabcolsep}{2.5pt}
\renewcommand{\arraystretch}{1.15}

\begin{tabular}{@{}lccc@{}}
\toprule

\rowcolor{TableHead}
\textbf{Predictor}
& \textbf{HumanEval}
& \textbf{AQuA}
& \textbf{MultiArith} \\

\midrule

\rowcolor{RowGray}
w/o Pair
& 89.47
& 88.58
& 98.40 \\

DeepSets
& 90.35
& 88.98
& 99.20 \\

\midrule

\rowcolor{OursBg}
\textbf{Full Brain}
& 92.98
& 89.76
& 99.80 \\

\bottomrule
\end{tabular}%

\endgroup
% \end{table}
\end{wrapfigure}

% The analysis paragraph for unseen combinations follows here.

%% file: tables/coverage.tex
% Place after the corresponding subsection heading
% and immediately before its analysis paragraph.
% ============================================================

\definecolor{TableHead}{RGB}{236,234,242}
\definecolor{OursBg}{RGB}{255,231,231}
\definecolor{RowGray}{RGB}{243,243,243}

% Highest score, including ties.
\providecommand{\resbest}[1]{%
  \textcolor{red}{\textbf{#1}}}

% Second-highest distinct score, including ties.
\providecommand{\ressecond}[1]{%
  \textcolor{blue}{\underline{#1}}}

\begin{wrapfigure}{R}{0.45\textwidth}
    \centering
\centering

\caption{
Candidate coverage / accuracy (\%).
}
\label{tab:candidate_quality}

\begingroup
\footnotesize
\setlength{\tabcolsep}{2pt}
\renewcommand{\arraystretch}{1.15}

\begin{tabular}{@{}lccc@{}}
\toprule

\rowcolor{TableHead}
\textbf{Generator}
& \textbf{HumanEval}
& \textbf{AQuA}
& \textbf{MultiArith} \\

\midrule

\rowcolor{RowGray}
Random
& 99.12\,/\,86.84
& 93.31\,/\,88.19
& 99.20\,/\,98.40 \\

Softmax
& 99.12\,/\,88.60
& 93.70\,/\,88.19
& 99.60\,/\,99.20 \\

\midrule

\rowcolor{OursBg}
\textbf{OT}
& 100.00\,/\,92.11
& 94.09\,/\,89.37
& 99.80\,/\,99.80 \\

\bottomrule
\end{tabular}%

\endgroup
\end{wrapfigure}

% The analysis paragraph for candidate quality follows here.

%% file: secs/3_conclu.tex
\section{Conclusion}
\label{sec:conclusion}

We presented TeamRoute, which separates offline learning of
collective outcomes from online agent selection.
The Experience Brain combines role, pairwise, and cardinality
factors in a latent score space, while the Rational Scheduler
uses skill-aware OT to generate candidates and sequentially
applies budget screening, quality filtering, and cost minimization.
Our analysis characterizes a limitation of additive latent scores
and provides conditional quality bounds for the selection rule.
Experiments show improved average accuracy and favorable
accuracy--budget trade-offs across the evaluated settings.
Ablations and diagnostic experiments further support structured
outcome prediction, selection among unseen combinations of known
agents, and transport-guided proposals.
Future work will examine previously unseen agent identities and
more reliable resource prediction under changing execution conditions.

%% file: secs/4_app.tex
% Include \appendix only once in the manuscript.
\clearpage
\appendix

\section{Supplementary Method Details}
\label{app:method_details}

\subsection{Predictor Parameterization and Training}
\label{app:predictor_details}

\paragraph{Shared features and indexed heads.}

A shared network maps $x$ to features
$\mathbf h_\theta(x)$ using layer normalization, an affine
projection, GELU, and dropout.
Role-indexed, unordered-pair-indexed, and cardinality-indexed
affine heads map these features to the factors in
Eq.~\eqref{eq:team_value}.
The indices refer to the fixed agent pool; sharing factors across
sets supports evaluation of new combinations of known agents,
not automatic generalization to previously unseen agent identities.

\paragraph{Output decoding.}

Let
$\operatorname{clip}(z;a,b)=\min\{b,\max\{a,z\}\}$.
For positive numerical thresholds $a_{\mathrm{prob}}$ and
$a_{\mathrm{cost}}$, define
\begin{equation}
\label{eq:app_output_links}
\psi(\mathbf z)
=
\begin{bmatrix}
\sigma(
\operatorname{clip}
(z^{\mathrm{acc}};-a_{\mathrm{prob}},a_{\mathrm{prob}})
)
\\
\sigma(
\operatorname{clip}
(z^{\mathrm{qual}};-a_{\mathrm{prob}},a_{\mathrm{prob}})
)
\\
\operatorname{expm1}(
\operatorname{clip}(z^{\mathrm{lat}};0,a_{\mathrm{cost}})
)
\\
\operatorname{expm1}(
\operatorname{clip}(z^{\mathrm{tok}};0,a_{\mathrm{cost}})
)
\end{bmatrix}.
\end{equation}
The clipping operations are inference-time numerical safeguards.
All additive factors refer to the raw, pre-clipping scores
$\mathbf z$, not the decoded outcomes $\psi(\mathbf z)$.

\paragraph{Losses and normalization.}

Index training observations by $n$, let
$\mathbf z_n=\mathbf z_\theta(x_n,S_n)$, and write
$\mathbf y_n=\mathbf y_n^{\mathrm{obs}}$.
Training uses raw correctness logits and sigmoid quality outputs:
\begin{align}
\mathcal L_{\mathrm{acc}}
&=
\frac{1}{|\mathcal D|}
\sum_n
\left[
\operatorname{softplus}(z_n^{\mathrm{acc}})
-
y_n^{\mathrm{acc}}z_n^{\mathrm{acc}}
\right],
\label{eq:app_accuracy_loss}\\
\mathcal L_{\mathrm{qual}}
&=
\frac{1}{|\mathcal D|}
\sum_n
\left[
\sigma(z_n^{\mathrm{qual}})
-
y_n^{\mathrm{qual}}
\right]^2.
\label{eq:app_quality_loss}
\end{align}

Let $\mathcal N_{\mathrm{cost}}$ index valid cost records and
$\varsigma_r>0$ be the floored training standard deviation of
$\log(1+y^r)$ for $r\in\{\mathrm{lat},\mathrm{tok}\}$.
The cost loss is
\begin{equation}
\label{eq:app_cost_loss}
\mathcal L_{\mathrm{cost}}
=
\frac{
\displaystyle
\sum_{n\in\mathcal N_{\mathrm{cost}}}
\sum_{r\in\{\mathrm{lat},\mathrm{tok}\}}
\left[
\frac{
z_n^r-\log(1+y_n^r)
}{
\varsigma_r
}
\right]^2
}{
2\max\{1,|\mathcal N_{\mathrm{cost}}|\}
}.
\end{equation}
Invalid cost records are omitted from this sum, rather than
assigned zero-cost targets.
The raw-cost reference scales $s_r$ used in selection are floored
medians of valid training costs; they are distinct from the
log-cost training scales $\varsigma_r$.
All scales and model parameters are fixed before testing.

\paragraph{Interpretation of resource estimates.}

Log-cost regression need not estimate the conditional arithmetic
mean after decoding.
Without clipping, its population squared-error target is
$z^{r,\dagger}=\mathbb E[\log(1+Y^r)\mid x,S]$, and generally
\begin{equation}
\label{eq:app_log_cost_target}
\exp\!\left(
\mathbb E[\log(1+Y^r)\mid x,S]
\right)-1
\neq
\mathbb E[Y^r\mid x,S].
\end{equation}
The method therefore uses decoded costs as operational estimates,
not as guaranteed unbiased expectations or calibrated upper bounds.
Theoretical statements involving true expected budgets require
their explicitly stated screening assumptions.

\subsection{Offline Semantic Construction}
\label{app:offline_semantics}

Let $\mathbf e_m$ and $\mathbf a_i$ be normalized embeddings of
skill and agent-role descriptions in the context embedding space.
For temperature $\vartheta>0$, define the semantic affinity
\begin{equation}
\label{eq:app_semantic_affinity}
A_{mi}
=
\frac{
\exp(\mathbf e_m^\top\mathbf a_i/\vartheta)
}{
\sum_j\exp(\mathbf e_m^\top\mathbf a_j/\vartheta)
}.
\end{equation}
Index training context-repeat groups by $q$, with observations
$\mathcal O_q$ and representation $x_q$.
For observation $o$, let
$v_o=(y_o^{\mathrm{acc}}+y_o^{\mathrm{qual}})/2$.
An agent-associated score averages outcomes of sets containing it:
\begin{equation}
\label{eq:app_role_association}
u_{qi}
=
\frac{
\sum_{o\in\mathcal O_q}
\mathbb I\{i\in S_o\}v_o
}{
\max\left\{
1,\sum_{o\in\mathcal O_q}\mathbb I\{i\in S_o\}
\right\}
}.
\end{equation}
This is an association statistic, not a standalone or causal
contribution estimate.
The skill target is
$\mathbf t_q=\operatorname{Softmax}(A\mathbf u_q/\vartheta)$.
Let $X$ and $T$ contain the contexts and targets as rows, and
$E_{\mathrm{skill}}$ contain the skill embeddings as rows.
A regularized fit combined with the semantic projection gives
\begin{equation}
\label{eq:app_skill_fit}
\begin{aligned}
\Theta
&=
(X^\top X+\lambda_W I)^{-1}
X^\top\log(T+\zeta_W),\\
W
&=
(1-\beta_W)E_{\mathrm{skill}}/\vartheta
+
\beta_W\Theta^\top,
\end{aligned}
\end{equation}
where $\lambda_W,\zeta_W>0$, $\beta_W\in[0,1]$, and the logarithm
is elementwise.

For each agent, form the outcome-weighted context centroid
\begin{equation}
\label{eq:app_agent_centroid}
\overline{\mathbf c}_i
=
\frac{
\displaystyle
\sum_q\sum_{o\in\mathcal O_q}
\mathbb I\{i\in S_o\}(\delta+v_o)x_q
}{
\displaystyle
\sum_q\sum_{o\in\mathcal O_q}
\mathbb I\{i\in S_o\}(\delta+v_o)
},
\qquad
\delta>0,
\end{equation}
setting it to zero when there are no contributing observations.
For mixing weight $\beta_E\in[0,1]$, define
\begin{equation}
\label{eq:app_agent_adaptation}
\widetilde{\mathbf e}_i
=
\operatorname{norm}\!\left(
(1-\beta_E)\mathbf a_i
+
\beta_E\operatorname{norm}(\overline{\mathbf c}_i)
\right),
\end{equation}
where normalization uses a positive norm floor.
Both $W$ and $C_{\mathrm{base}}$ depend only on training observations.
In a held-out-combination protocol, excluded sets must be omitted
from these construction stages as well as from Brain training.

\subsection{Generalized Sinkhorn Updates}
\label{app:sinkhorn}

Restrict computation to available agent columns and let
\begin{equation}
\label{eq:app_sinkhorn_kernel}
\mathbf K_t
=
\exp(-C_{t,\mathcal I_t}/\varepsilon),
\qquad
\gamma
=
\frac{\rho}{\rho+\varepsilon}.
\end{equation}
Starting from a positive vector $\mathbf v$, alternate
\begin{equation}
\label{eq:app_sinkhorn_updates}
\mathbf u
\leftarrow
\boldsymbol\mu_t\oslash(\mathbf K_t\mathbf v),
\qquad
\mathbf v
\leftarrow
\left[
\boldsymbol\nu_{t,\mathcal I_t}
\oslash(\mathbf K_t^\top\mathbf u)
\right]^\gamma.
\end{equation}
The exponent follows from the relaxed column marginal.
At a stationary point, writing
$\mathbf q=P^\top\mathbf 1_M$ gives
$\mathbf v=(\boldsymbol\nu/\mathbf q)^{\rho/\varepsilon}$
and
$\mathbf q=\mathbf v\odot(\mathbf K_t^\top\mathbf u)$;
substitution yields Eq.~\eqref{eq:app_sinkhorn_updates}.

The implementation uses log-domain updates.
After termination, recompute
$\mathbf u=\boldsymbol\mu_t\oslash(\mathbf K_t\mathbf v)$
and set
\begin{equation}
\label{eq:app_transport_recovery}
P_{t,\mathcal I_t}
=
\operatorname{diag}(\mathbf u)
\mathbf K_t
\operatorname{diag}(\mathbf v).
\end{equation}
Unavailable columns remain zero.
The row marginal is preserved up to numerical precision, while
finite-iteration error is not assumed to vanish.
The column marginal is neither fixed to the capacity prior nor
constrained by a hard upper bound.

\section{Proofs of the Theoretical Results}
\label{app:proofs}

\subsection{Proof of Proposition~\ref{prop:additive_limit}}
\label{app:proof_additive}

\begin{proof}
Fix $x$, $B$, and distinct $i,j,\ell,h\notin B$.
All sets in $\mathcal Q_B$ have cardinality $|B|+2$.
For any additive score $A_x$, its contrast is
\begin{equation}
\label{eq:app_additive_cancellation}
A_x(S_{ij})
+
A_x(S_{\ell h})
-
A_x(S_{ih})
-
A_x(S_{\ell j})
=
0.
\end{equation}
Every background contribution occurs equally often with positive
and negative signs.
Each of the four varying agents also appears once with each sign,
and the common cardinality contribution cancels.

Let $e(S)=f_x(S)-A_x(S)$.
Substituting into Eq.~\eqref{eq:four_team_contrast} gives
\[
\Xi_x
=
e(S_{ij})
+
e(S_{\ell h})
-
e(S_{ih})
-
e(S_{\ell j}).
\]
The triangle inequality yields
\[
|\Xi_x|
\leq
\sum_{S\in\mathcal Q_B}|e(S)|
\leq
4\max_{S\in\mathcal Q_B}|e(S)|.
\]
Dividing by four proves the claim.
\end{proof}

\paragraph{Relation to the implemented predictor.}

For the raw correctness score in Eq.~\eqref{eq:team_value},
role terms, cardinality terms, pairs within $B$, and pairs
joining $B$ to a varying agent all cancel in the same contrast.
The remaining terms are
\begin{equation}
\label{eq:app_pair_contrast}
\widehat\Xi_x^{\mathrm{score}}
=
p_{ij}^{\mathrm{acc}}(x)
+
p_{\ell h}^{\mathrm{acc}}(x)
-
p_{ih}^{\mathrm{acc}}(x)
-
p_{\ell j}^{\mathrm{acc}}(x).
\end{equation}
Thus, removing the pair head enforces a zero raw-score contrast,
whereas the full model can represent nonzero contrasts.
The background set permits comparison at a common admissible
cardinality and can contain mandatory agents.

\paragraph{Scope.}

The reference logit $f_x$ is finite only when the corresponding
correctness probability lies strictly between zero and one.
The proposition concerns approximation in the raw score space,
before nonlinear decoding or numerical clipping.
It is not a lower bound on classification accuracy or decoded
probability error.
In particular, a sigmoid applied to additive scores can itself
produce a nonzero probability-space contrast.
The result does not establish unique identification of factors,
universal sufficiency of pairwise interactions, or a limitation
of arbitrary Deep Sets or attention-based set networks.

\subsection{Proof of Theorem~\ref{thm:decision_error}}
\label{app:proof_decision}

\begin{proof}
Condition on the current context, resource snapshot, candidate
collection, preferences, and tolerance.
Because $\mathcal V_t$ is finite and nonempty, a true-quality
maximizer within the screened collection exists:
\[
S_t^{\mathcal V}
\in
\arg\max_{S\in\mathcal V_t}Q_t(S).
\]
Membership of $S_t^\star$ in $\mathcal V_t(\tau_t)$ implies
\begin{equation}
\label{eq:app_tolerance_optimality}
\widehat Q_t(S_t^\star)
\geq
\max_{S\in\mathcal V_t}\widehat Q_t(S)-\tau_t
\geq
\widehat Q_t(S_t^{\mathcal V})-\tau_t.
\end{equation}
Both sets belong to $\mathcal V_t$, so the assumed prediction-error
bound applies to each.
Consequently,
\begin{equation}
\label{eq:app_screened_error}
\begin{aligned}
Q_t(S_t^{\mathcal V})-Q_t(S_t^\star)
={}&
\bigl[
Q_t(S_t^{\mathcal V})
-
\widehat Q_t(S_t^{\mathcal V})
\bigr]\\
&+
\bigl[
\widehat Q_t(S_t^{\mathcal V})
-
\widehat Q_t(S_t^\star)
\bigr]\\
&+
\bigl[
\widehat Q_t(S_t^\star)
-
Q_t(S_t^\star)
\bigr]\\
\leq{}&
\epsilon_t+\tau_t+\epsilon_t.
\end{aligned}
\end{equation}
The left-hand side is nonnegative by the definition of
$S_t^{\mathcal V}$, proving Eq.~\eqref{eq:screened_quality_bound}.

Under Eq.~\eqref{eq:screening_assumption}, the screened collection
is precisely $\mathcal C_t\cap\mathcal F_t$.
Hence
\[
Q_t(S_t^{\mathrm{oracle}})
-
Q_t(S_t^{\mathcal V})
=
\Delta_t^{\mathrm{cand}}.
\]
Adding this identity to Eq.~\eqref{eq:app_screened_error} gives
\begin{equation}
\label{eq:app_final_decision_bound}
Q_t(S_t^{\mathrm{oracle}})
-
Q_t(S_t^\star)
\leq
\Delta_t^{\mathrm{cand}}
+
2\epsilon_t+\tau_t.
\end{equation}
Correct screening makes $S_t^\star$ truly feasible, so optimality
of $S_t^{\mathrm{oracle}}$ gives nonnegativity of this final gap.
\end{proof}

\paragraph{A sufficient outcome-error condition.}

The theorem uses quality errors after decoding.
Let
$\mathbf D_s
=
\operatorname{diag}
(1,1,s_{\mathrm{lat}},s_{\mathrm{tok}})$
and
$\widetilde{\boldsymbol\alpha}_t
=
[\alpha_{t,\mathrm{acc}},
 \alpha_{t,\mathrm{qual}},0,0]^\top$.
Since $\|\widetilde{\boldsymbol\alpha}_t\|_1=1$,
a sufficient condition is
\begin{equation}
\label{eq:uniform_outcome_error}
\max_{S\in\mathcal V_t}
\left\|
\mathbf D_s^{-1}
\bigl(
\widehat{\mathbf y}_\theta(x_t,S)-\mathbf y(x_t,S)
\bigr)
\right\|_\infty
\leq
\epsilon_t.
\end{equation}
Indeed, H\"older's inequality gives
\[
|\widehat Q_t(S)-Q_t(S)|
=
\left|
\widetilde{\boldsymbol\alpha}_t^\top
\mathbf D_s^{-1}
(\widehat{\mathbf y}_\theta-\mathbf y)
\right|
\leq
\epsilon_t.
\]
This condition is imposed on decoded outcomes, not on logits or
log-cost training targets, and is not guaranteed by a low
empirical training loss.

\paragraph{Interpretation.}

The first bound holds relative to the actual screened candidates
without assuming their true feasibility.
The oracle bound additionally requires correct screening on those
candidates; neither log-cost regression nor slot reservation alone
establishes this condition.
Cost minimization satisfies the quality bound because the chosen
set remains within $\mathcal V_t(\tau_t)$, not because true cost
optimality has been proved.
The argument is conditional on a single context and does not
require independence between candidate generation and prediction.
It does not establish cumulative multi-step performance or
robustness to unmodeled changes in execution latency.

\paragraph{Connection to the diagnostic experiments.}

Unseen-combination accuracy tests selection among held-out sets
of known agents; it does not provide a uniform prediction-error
guarantee.
Likewise, empirical coverage---whether at least one executed
candidate answers correctly---is distinct from
$\Delta_t^{\mathrm{cand}}$, which compares expected quality with
a feasible oracle.
Coverage and final accuracy provide complementary diagnostics,
not a numerical verification of the theorem's oracle gap.

\section{Additional Experimental Settings}
\label{app:additional_experiments}

\subsection{Dataset Details}
\label{app:datasets_evaluation}

We evaluate TeamRoute on nine benchmarks covering broad-domain
reasoning, mathematics, programming, multi-hop question answering,
and medical diagnosis.
Table~\ref{tab:app_benchmarks} summarizes the datasets, task
categories, and evaluation metrics.

We use public dataset splits and official evaluation procedures
where available.
All methods use \texttt{gpt-oss-120b} as the backbone and are
evaluated on the same query set for each benchmark.
For methods requiring offline optimization, we adopt a common
few-shot training budget of 40--80 queries per benchmark,
sampled from the corresponding training split.
The underlying LLM agents remain frozen during adaptation.

\begin{table}[htbp]
\centering
\caption{Datasets, task categories, and evaluation metrics.}
\label{tab:app_benchmarks}

\begingroup
\small
\setlength{\tabcolsep}{6pt}
\renewcommand{\arraystretch}{1.15}

\begin{tabularx}{\linewidth}{
@{}l>{\raggedright\arraybackslash}Xl@{}
}
\toprule
\textbf{Dataset}
& \textbf{Task category}
& \textbf{Metric} \\
\midrule

MMLU~\citep{hendrycks2020measuring}
& Broad-domain reasoning
& Accuracy \\

GSM8K~\citep{gsm8k_cobbe2021}
& Grade-school math reasoning
& Accuracy \\

MultiArith~\citep{roy2015solving}
& Arithmetic reasoning
& Accuracy \\

SVAMP~\citep{patel2021nlp}
& Mathematical word problems
& Accuracy \\

AQuA~\citep{ling2017program}
& Algebraic reasoning
& Accuracy \\

HumanEval~\citep{chen2021evaluating}
& Code generation
& Pass@1 / Accuracy \\

DS-1000~\citep{ds1000_lai2023}
& Code reasoning and debugging
& Pass@1 / Accuracy \\

HotpotQA~\citep{yang2018hotpotqa}
& Multi-hop question answering
& Accuracy / F1 \\

DDXPlus~\citep{fansi2022ddxplus}
& Medical diagnosis reasoning
& Accuracy \\

\bottomrule
\end{tabularx}

\endgroup
\end{table}

\subsection{Task-Specific Agent Pool Configuration}
\label{app:agent_pools}

We construct task-specific agent pools using a shared backbone
model and specialized role prompts.
Agents are differentiated by their functional responsibilities
and dynamically selected according to the task context.

\paragraph{Math-oriented agents.}
These agents specialize in problem formalization, quantitative
relation analysis, solution planning, numerical computation,
and independent verification.
Their complementary responsibilities include identifying
assumptions, tracing intermediate steps, checking arithmetic
consistency, and exploring alternative solution methods.

\paragraph{Code-oriented agents.}
These agents specialize in specification analysis, algorithm
design, implementation planning, and correctness checking.
Their responsibilities cover programming-language and library
semantics, data structures, dataflow, boundary cases, testing,
and computational efficiency.

\paragraph{Open-domain QA agents.}
These agents specialize in question interpretation,
domain-specific reasoning, evidence assessment, and
consistency checking.
Their responsibilities include decomposing questions,
examining alternative explanations, identifying unsupported
assumptions, and reconciling conflicting evidence.

\paragraph{Aggregation agent.}
A separate aggregation component integrates the selected
specialists' contributions or selects among their candidate
solutions to produce the final response.

\subsection{Prompt Construction}
\label{app:prompt_construction}

Our prompts comprise a shared task description, a role-specific
instruction, and a task-dependent output requirement.
Selected agents process the same task context independently,
while their role instructions encourage complementary
contributions.

\par\medskip
\noindent\textbf{Generic agent system prompt.}
\par\nobreak

\begin{lstlisting}[style=teamrouteprompt]
You are a specialized expert for the given task.

Role: {role_name}
Responsibility: {role_description}

Analyze the task independently from your assigned perspective.
Follow the task constraints and provide the requested output.

Output requirement: {output_contract}
\end{lstlisting}

\par
\noindent\textbf{Task context prompt.}
\par\nobreak

\begin{lstlisting}[style=teamrouteprompt]
[TASK]
{task_description}

[TASK-SPECIFIC CONSTRAINTS]
{applicable_constraints}
\end{lstlisting}

\par
\noindent\textbf{Aggregation prompt.}
\par\nobreak

\begin{lstlisting}[style=teamrouteprompt]
Given the original task and the selected experts' contributions,
produce a single final solution.

Treat expert outputs as advisory evidence. Resolve disagreements
against the task requirements rather than following them blindly.
Follow the required output format.

[TASK]
{task_description}

[SELECTED EXPERT CONTRIBUTIONS]
{role-labelled_outputs}

[OUTPUT REQUIREMENT]
{final_output_contract}
\end{lstlisting}

\paragraph{Task-specific instantiation.}
For mathematical tasks, prompts emphasize quantity interpretation,
explicit derivation, and numerical verification.
For coding tasks, they emphasize input--output requirements,
implementation semantics, and executable correctness.
Depending on the task, specialists provide structured advice
or complete candidate solutions.

\subsection{Skill Demand Decomposition}
\label{app:skill_demand_decomposition}

We define a compact set of task-specific skill descriptions
covering problem interpretation, solution construction,
implementation or computation, and verification.
These descriptions specify complementary capability dimensions
for routing rather than a one-to-one assignment of skills
to agents.

Given a context embedding $x_t\in\mathbb R^d$, an offline-fitted
projection $W\in\mathbb R^{M\times d}$ produces a normalized
distribution over the $M$ skills:
\begin{equation}
\label{eq:app_skill_demand_distribution}
\boldsymbol\mu_t
=
\operatorname{Softmax}(Wx_t),
\qquad
\mu_{t,m}\geq0,
\qquad
\sum_{m=1}^{M}\mu_{t,m}=1.
\end{equation}
The projection combines semantic representations with training
execution outcomes, as described in
Appendix~\ref{app:offline_semantics}.
It remains frozen during inference, while
$\boldsymbol\mu_t$ is recomputed for each context.
Each component represents the relative demand for a skill,
allowing multiple capabilities to contribute to the same task.

\paragraph{Role in routing.}

The skill-demand distribution guides transport in two ways.
It specifies the required skill marginal and modulates the
semantic cost through
$C_t=\operatorname{diag}(\mathbf 1_M+\boldsymbol\mu_t)
C_{\mathrm{base}}$.
A more strongly demanded skill therefore receives greater
transport mass and a larger penalty for semantic mismatch.
This mechanism guides candidate generation, while the
Experience Brain subsequently evaluates the collective
quality and cost of the resulting agent sets.

\subsection{Optimization Hyperparameters}
\label{app:optimization_hyperparameters}

Table~\ref{tab:optimization_hyperparameters} summarizes
the optimization and routing settings.
We train the Experience Brain using AdamW, with each
training example corresponding to a context--agent-set
observation.
Early stopping monitors the validation loss, and the
checkpoint with the lowest validation loss is retained.
The coefficient $\lambda_{\mathrm{cost}}$ weights the
cost-prediction term in Eq.~\eqref{eq:training_loss};
it is distinct from the cost preferences used for
online selection.

\begin{table}[htbp]
\centering
\caption{
Optimization and routing hyperparameters for TeamRoute.
The hidden dimension refers to the Experience Brain's
shared feature network, not the sentence encoder's
output dimension.
}
\label{tab:optimization_hyperparameters}

\begingroup
\small
\setlength{\tabcolsep}{6pt}
\renewcommand{\arraystretch}{1.15}

\begin{tabularx}{\linewidth}{
@{}>{\raggedright\arraybackslash}X
>{\raggedright\arraybackslash}p{0.40\linewidth}@{}
}
\toprule
\textbf{Parameter}
& \textbf{Setting} \\
\midrule

\multicolumn{2}{@{}l}{\textit{Experience Brain}} \\
\addlinespace[2pt]

Optimizer
& AdamW \\

Learning rate
& $5\times10^{-4}$ \\

Weight decay
& $0.01$ \\

Batch size
& 64 context--agent-set examples \\

Shared hidden dimension
& 64 \\

Activation function
& GELU \\

Dropout probability
& $0.3$ \\

Maximum training epochs
& 240 \\

Early-stopping patience
& 24 epochs \\

Gradient-norm clipping threshold
& $1.0$ \\

Cost-prediction loss weight $\lambda_{\mathrm{cost}}$
& $0.2$ \\

\midrule
\multicolumn{2}{@{}l}{\textit{Optimal-transport routing}} \\
\addlinespace[2pt]

Entropy regularization $\varepsilon$
& $0.1$ \\

Capacity-marginal KL penalty $\rho$
& $0.5$ \\

Maximum Sinkhorn iterations
& 160 \\

\bottomrule
\end{tabularx}

\endgroup
\end{table}

For candidate generation, generalized Sinkhorn scaling
is performed in the log domain with a final row-scaling
update.
The iteration limit controls numerical computation and
does not assume exact convergence to the transport optimum.

The backbone LLM and sentence encoder remain frozen
throughout training and evaluation.
After offline learning, the Experience Brain, skill-demand
projection $W$, and base semantic cost matrix
$C_{\mathrm{base}}$ are fixed during inference.
Skill demands, context-adjusted costs $C_t$, and transport
plans are recomputed for each routing context without
updating these learned components.

\subsection{Execution-Cost Analysis}
\label{app:cost_protocol}

We compare TeamRoute and DMoA by varying one execution budget
while holding the other fixed.
The token-budget sweep fixes the latency limit at
$60\,\mathrm{s}$, and the latency-budget sweep fixes the token
limit at $6000$.
The evaluated configurations are
\begin{equation}
\label{eq:app_cost_budgets}
\begin{aligned}
\text{Token sweep:}\quad&
B^{\mathrm{lat}}=60\,\mathrm{s},\quad
B^{\mathrm{tok}}\in\{1500,3000,6000\},\\
\text{Latency sweep:}\quad&
B^{\mathrm{tok}}=6000,\quad
B^{\mathrm{lat}}\in\{10,30,60\}\,\mathrm{s}.
\end{aligned}
\end{equation}
Both methods are compared at the same budget pairs.
The horizontal axes represent configured limits rather than
realized token consumption or measured execution latency.
The curves therefore evaluate accuracy under different resource
allowances, not equal realized costs or guaranteed budget compliance.

\subsection{Generalization to Unseen Agent Combinations}
\label{app:unseen_combinations}

\paragraph{Combination holdout.}

We retain the original training, validation, and test query splits.
With ten agents and admissible cardinalities
$\mathcal K=\{2,3,4\}$, there are
$\binom{10}{2}+\binom{10}{3}+\binom{10}{4}=375$
complete combinations.
We hold out twenty percent within each cardinality, yielding
a common family $\mathcal S_{\mathrm{hold}}$ of 75 sets.

\begin{table}[htbp]
\centering
\caption{
Cardinality-stratified combination holdout.
Counts refer to distinct agent sets.
}
\label{tab:app_combination_holdout}

\small
\begin{tabular}{@{}lrrr@{}}
\toprule
\textbf{Set size}
& \textbf{All}
& \textbf{Held out}
& \textbf{Remaining}\\
\midrule
$k=2$ & 45 & 9 & 36\\
$k=3$ & 120 & 24 & 96\\
$k=4$ & 210 & 42 & 168\\
\midrule
\textbf{Total} & 375 & 75 & 300\\
\bottomrule
\end{tabular}
\end{table}

All records associated with $\mathcal S_{\mathrm{hold}}$ are
removed from training and validation and do not contribute to
predictor fitting, early stopping, or hyperparameter selection.
The remaining training data cover all agents, all 45 unordered
pairs, and all admissible cardinalities.
Pair coverage includes co-occurrence in larger retained sets;
a held-out two-agent set can therefore have its pair represented
within a larger training combination.
This protocol tests unseen complete combinations, not unseen
agents, pairs, or activation sizes.

\paragraph{Predictors and selection.}

Full Brain, w/o Pair, and DeepSets are trained from scratch on
the same filtered data.
Full Brain retains the role, pairwise, and cardinality factors;
w/o Pair removes only the pairwise factors.
DeepSets uses the query-conditioned sum-pooling implementation.

For each test query, every predictor scores the same 75 held-out
sets and applies the sequential selection rule from
Section~\ref{sec:set_selection}.
Predicted latency and token consumption determine budget
admissibility.
Predicted correctness and auxiliary quality form
$\widehat Q_t$, candidates within $\tau_t$ of the best predicted
quality are retained, and predicted weighted cost determines
the final choice.
Budgets, quality weights, tolerance, and cost preferences are
shared across predictors.
No OT prior score is added to the selection criterion.

Only the chosen sets are executed.
Selections of the same set for the same query share one execution,
so at most three distinct selected-set executions are needed
per query.
We report the accuracy of each predictor's selected answer.
Because candidates are supplied directly, this experiment
isolates predictor-guided selection from OT candidate generation.

\subsection{Candidate Coverage and Selection Quality}
\label{app:candidate_quality}

\paragraph{Controlled setup.}

We fix the test queries, original Full Brain checkpoint, and
selection-policy parameters without retraining the Brain.
Random, Softmax, and OT each propose twelve distinct sets per
query, with four sets for each cardinality in $\{2,3,4\}$.
Within each cardinality, Gumbel-perturbed ranking of the
proposal weights selects candidates without replacement.
This diagnostic replaces deterministic top-$J_k$ truncation
with matched-budget stochastic sampling while keeping the
candidate count and cardinality allocation fixed.

\paragraph{Generators and final selection.}

Random assigns equal weights to combinations within a fixed
cardinality and samples them uniformly.
Softmax replaces Sinkhorn with cost-based softmax normalization
to produce agent weights from the original transport costs.
OT uses column masses of the original Sinkhorn plan,
$\mathbf w_t=P_t^\top\mathbf 1_M$.
Generator-specific weights guide proposals but do not enter
the final selection score.

Every generator uses the same frozen Brain and the same
budget-screening, quality-tolerance, and cost-minimization rule.
Candidate correctness labels are used only for evaluation.

\paragraph{Metrics.}

Let $\mathcal U_{\mathrm{test}}$ contain $n$ test queries.
For generator $g$, write $\mathcal C_g(u)$ for its candidate
family, $S_g^\star(u)$ for the selected set, and
$r(u,S)\in\{0,1\}$ for the correctness of the evaluated answer.
Candidate coverage and final accuracy are
\begin{align}
\operatorname{Coverage}_g
&=
\frac{100}{n}
\sum_{u\in\mathcal U_{\mathrm{test}}}
\max_{S\in\mathcal C_g(u)}r(u,S),
\label{eq:app_candidate_coverage}\\
\operatorname{FinalAcc}_g
&=
\frac{100}{n}
\sum_{u\in\mathcal U_{\mathrm{test}}}
r\bigl(u,S_g^\star(u)\bigr).
\label{eq:app_candidate_final_accuracy}
\end{align}

All proposed candidates are evaluated for this diagnostic,
and both metrics use the same candidate outcomes.
Their difference measures the fraction of queries with a
correct proposal that the selector does not choose.
Unlike the default online procedure, executing all candidates
is needed only to measure diagnostic coverage.
Neither metric directly estimates the expected feasible-oracle
gap in Theorem~\ref{thm:decision_error}.

\subsection{Scalability Configurations}
\label{app:scalability_settings}

Each configuration is represented by $(N,K)$, where $N$ is the
agent-pool size and $K$ is the maximum number of agents selected
for a routing decision.
We evaluate
\[
(N,K)\in\{(1,1),(5,3),(10,4),(15,5)\}.
\]
The selected cardinality $|S_t|$ is bounded by $K$ and need not
always attain that limit.
The configuration $(1,1)$ has only one possible nonempty agent
set; the larger configurations permit alternative combinations.
Figure~\ref{fig:scalability} reports accuracy on HumanEval,
AQuA, and MultiArith.

Because the pool size and activation limit increase together,
this experiment measures the combined effect of the two changes.
It does not isolate their individual contributions or measure
routing runtime, memory scaling, or throughput.
Accuracy across these configurations does not by itself establish
zero-shot adaptation to newly introduced agent identities.

\clearpage
\section{Showcases}
\label{app:showcases}

The following examples illustrate stepwise role configurations
for MultiArith, HumanEval, and AQuA.
Each column denotes a reasoning step, with the listed roles
forming a parallel team.

\begin{figure}[htbp]
    \centering
    \includegraphics[width=\linewidth]{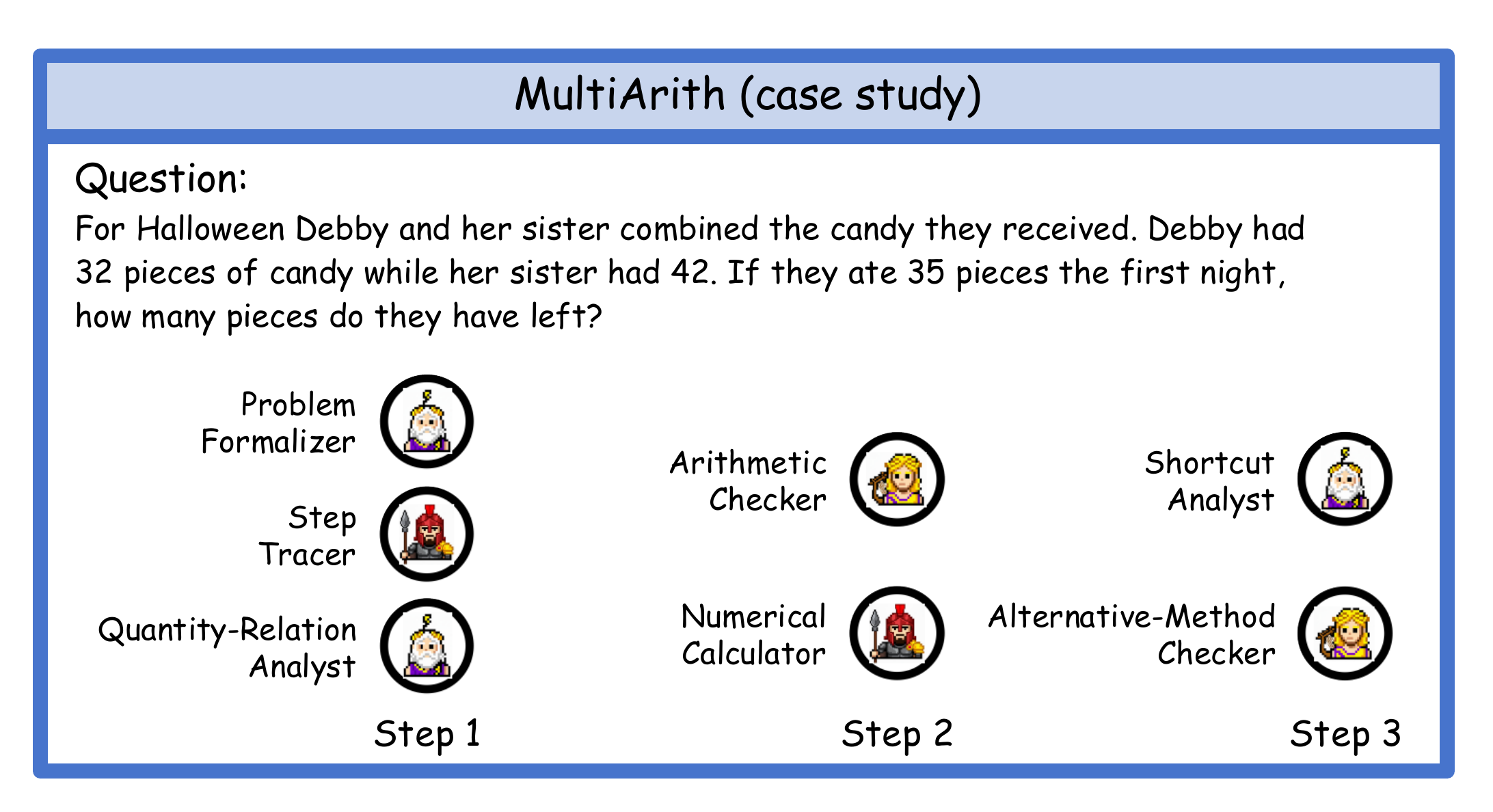}
    \caption{Case study on MultiArith.}
    \label{fig:showcase_multiarith}
\end{figure}

\begin{figure}[htbp]
    \centering
    \includegraphics[width=\linewidth]{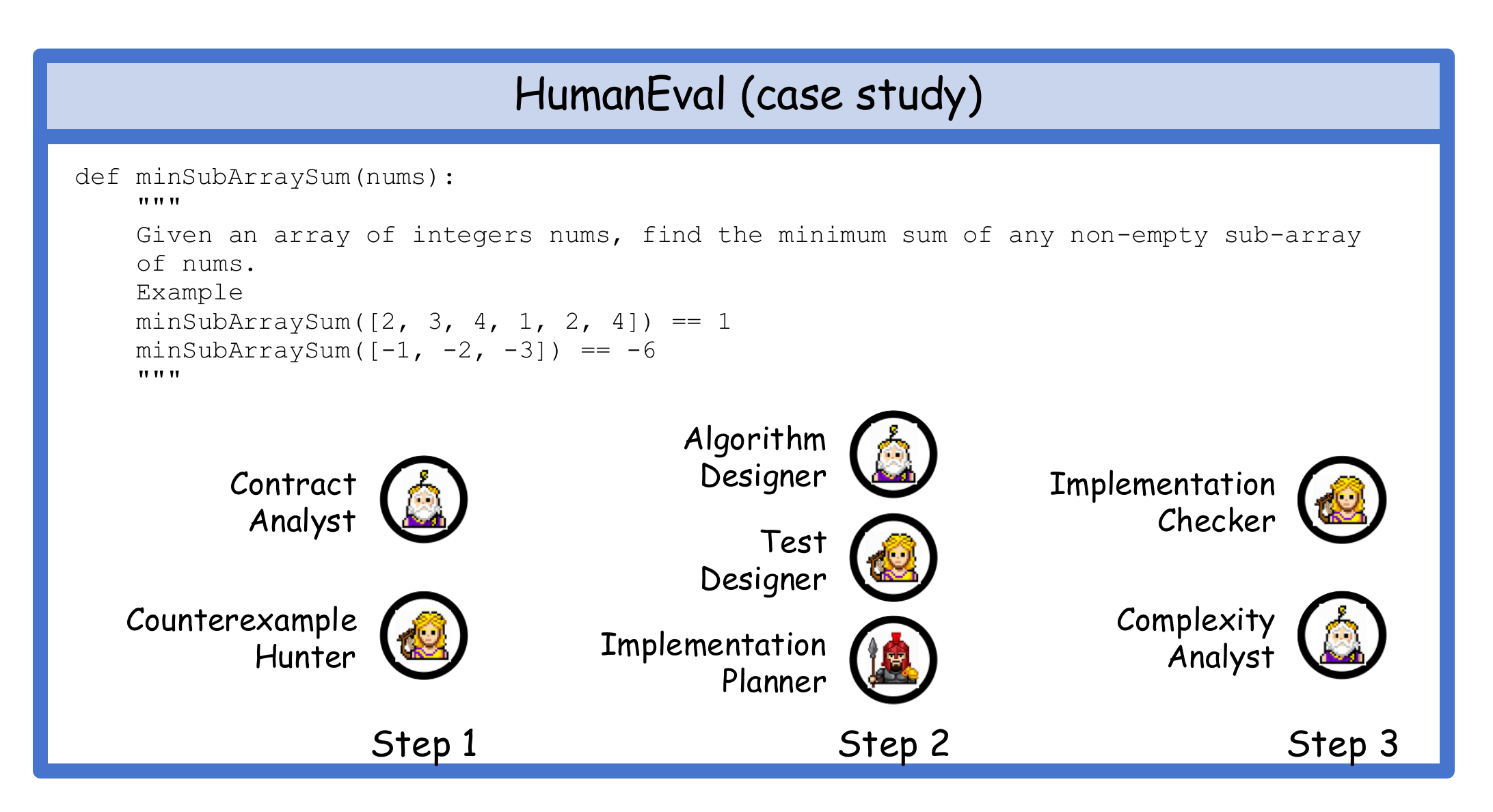}
    \caption{Case study on HumanEval.}
    \label{fig:showcase_humaneval}
\end{figure}

\begin{figure}[htbp]
    \centering
    \includegraphics[width=\linewidth]{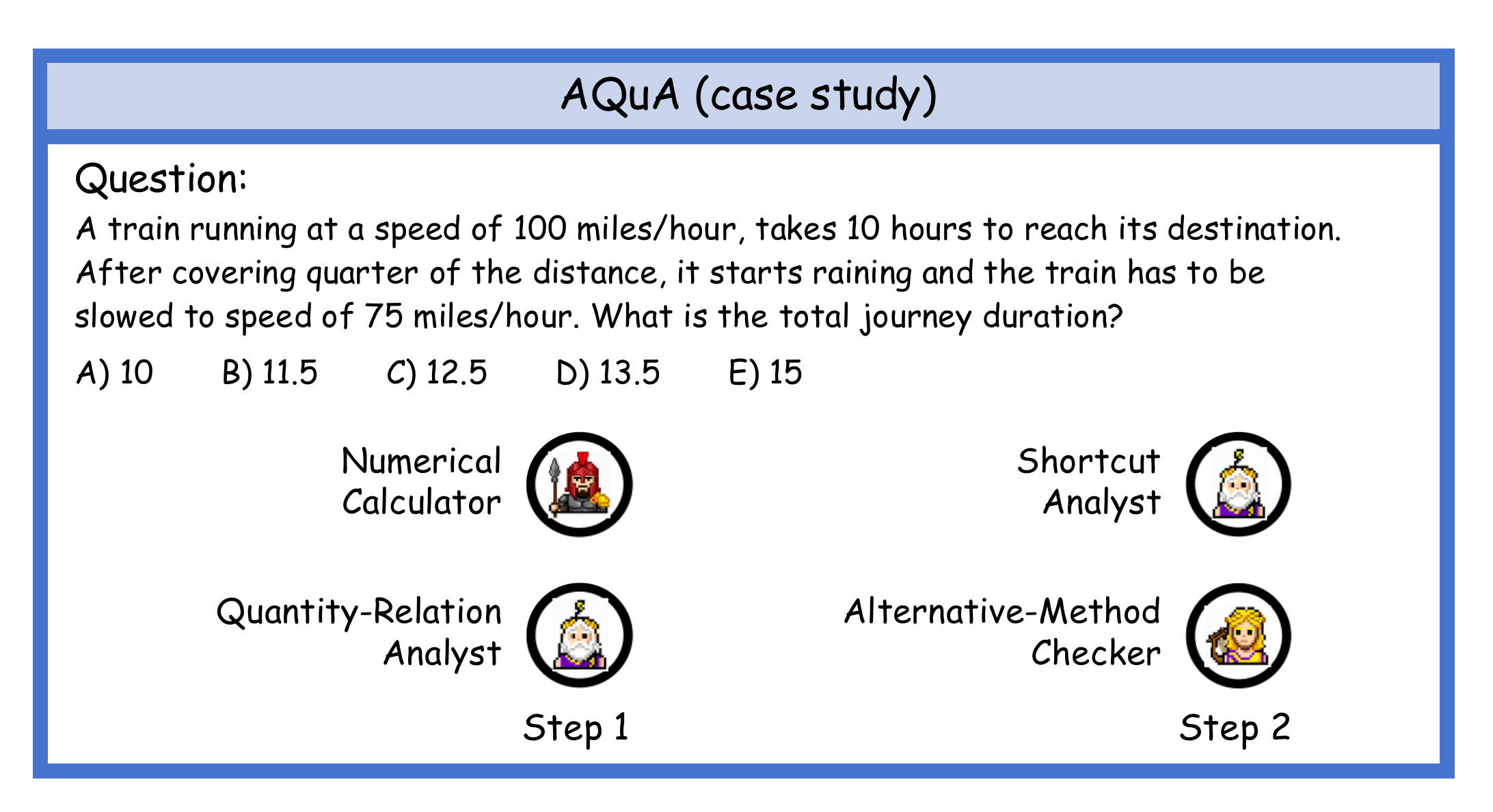}
    \caption{Case study on AQuA}
    \label{fig:showcase_aqua}
\end{figure}